\documentclass[pdflatex,sn-nature]{sn-jnl}

\usepackage{tabularx}
\usepackage{graphicx}
\usepackage{multirow}
\usepackage{amsmath,amssymb,amsfonts}
\usepackage{amsthm}
\usepackage[title]{appendix}
\usepackage{xcolor}
\usepackage{textcomp}
\usepackage{manyfoot}
\usepackage{booktabs}
\usepackage{indentfirst}
\usepackage{placeins}

\theoremstyle{thmstyleone}

\theoremstyle{thmstyletwo}

\theoremstyle{thmstylethree}

\renewcommand{\vec}[1]{\mathbf{#1}}
\begin{document}

\title[MBHB model for the QPEs in Ansky]{Resolving the Ansky anomaly: a binary black hole model for its quasi-periodic eruptions}

\author[1]{\fnm{Huojun} \sur{Li}}

\author*[1,2]{\fnm{Xian} \sur{Chen}}\email{xian.chen@pku.edu.cn}

\author[1,2]{\fnm{Fukun} \sur{Liu}}

\author[3]{\fnm{Shuo} \sur{Li}}

\affil[1]{\orgdiv{Department of Astronomy, School of Physics}, \orgname{Peking University}, \orgaddress{\city{Beijing}, \postcode{100871}, \country{P. R. China}}}

\affil[2]{\orgdiv{Kavli Institute for Astronomy and Astrophysics}, \orgname{Peking University}, \orgaddress{\city{Beijing}, \postcode{100871}, \country{P. R. China}}}

\affil[3]{\orgdiv{National Astronomical Observatories}, \orgname{Chinese Academy of Sciences}, \orgaddress{\city{Beijing}, \postcode{100012}, \country{P. R. China}}}

\abstract{Massive black hole binaries (MBHBs) form in galaxy mergers and are
expected to be widespread in galactic nuclei. Although the majority remain invisible,
their presence is occasionally revealed, for example through Kozai--Lidov
perturbations of stars that lead to tidal disruption events (TDEs). Here we
show that the quasi-periodic eruptions (QPEs) of Ansky (SDSS J1335+0728)
provide direct evidence for such a process. Its four reported anomalies, namely
five years of stochastic optical/UV variability before the eruptions, a
recurrence time that doubled from 2024 to 2025, eruptions four times more energetic
in 2025, and an increasing period during 2025--2026, all follow from one star
orbiting one member of an MBHB. According to our simulations, the star,
likely captured via the Hills mechanism, began transferring mass in 2019 and
has produced the optical/UV variability seen since then. The transfer became
unstable in mid-2022, which widened the stellar orbit and eventually led to
the onset of Kozai--Lidov oscillations in mid-2023.
These oscillations produced the sequence observed in later years. In 2024,
the orbit was nearly circular, with two disc crossings per orbit. By 2025,
it was highly eccentric, with one crossing per
orbit, which doubled the recurrence time and made the eruptions four times as
energetic.
Mass transfer resumed on the eccentric orbit, lengthening the period from 10 to 14 days.
QPEs thus open a new electromagnetic window on hidden MBHBs and
offer nearby targets for future gravitational-wave observatories.}

\maketitle

\section*{Introduction}

Massive black hole binaries (MBHBs) are natural products of galaxy mergers and
could be ubiquitous in galactic nuclei \cite{Rees_1980,Volonteri_2002}. They can
generate the nanohertz gravitational-wave (GW) background reported by pulsar
timing arrays \cite{Agazie_2023,Xu_2023,Reardon_2023,EPTA-Collaboration_2023} and are prime targets for the future Laser Interferometer Space
Antenna (LISA) \cite{Colpi_2024}. Normally, MBHBs are nearly invisible
electromagnetically, but they perturb surrounding stars onto highly eccentric
orbits through Kozai--Lidov oscillations, raising the likelihood of tidal
disruption events (TDEs) and thereby revealing an otherwise undetectable
population \cite{Ivanov_2005,Chen_2009}. Evidence for such
perturbations has been found in interrupted TDE light curves
\cite{Liu_2009,Liu_2014,Shu_2020}.

Quasi-periodic eruptions (QPEs), a recently discovered class of recurring
soft X-ray transients \cite{Miniutti_2019}, often
emerge years after TDEs in the same galactic nuclei \cite{Nicholl_2024,Chakraborty_2025a}. Their short,
rapid eruptions point to a stellar-sized object orbiting within hundreds of
gravitational radii of the massive black hole (MBH) \cite{Xian_2021,Linial&Metzger_2023}.
Depositing a star that close to an MBH likely requires the Hills mechanism
\cite{Hills_1988,Linial&Metzger_2023}, but the classical one cannot
account for the inferred QPE rate, suggesting an additional supply of binaries,
possibly through perturbations from a secondary MBH \cite{Cao_2025}.
Host-galaxy demographics reinforce this connection between QPEs and MBHBs since
the QPE hosts are
over-represented among post-starburst galaxies \cite{Wevers_2022}, often merger
remnants and thus natural sites for MBHBs.

Several studies have already sought evidence for MBHBs in QPEs. For
example, the long-term sinusoidal modulation of the QPE timing in GSN 069 has
been interpreted as a Roemer delay arising from the orbital motion of an MBHB
\cite{Miniutti_2024}, although other interpretations exist
\cite{Franchini_2023,Chakraborty_2025,Zhou_2025,Chakraborty_2026,Zhou_2026,Zeng_2026}.
Alternatively, a potentially more
discriminating test is to look for changes in the eccentricity of the
stellar orbit driven by Kozai--Lidov oscillations. This idea can qualitatively explain the changing
periods in some QPEs \cite{King_2025}, though detailed modeling is needed.

Among the known QPEs, Ansky, located in SDSS J1335+0728, stands out with
several anomalies never observed together in any other source
\cite{Hernandez-Garcia_2025a,Hernandez-Garcia_2025b,Chakraborty_2026}.  (1) The
QPE recurrence time (or ``period'') doubled between 2024 and 2025.  (2) The
typical eruption energy increased by a factor of $\sim 4$ between 2024 and
2025, along with an increase in the durations of the eruptions.  (3) The
recurrence time further increased from 10 to 12 days in 2025 and possibly
up to 14 days in 2026. (4) The optical variability, which began in 2019,
shows an exceptionally slow decay and stochastic fluctuations that are
difficult to explain in either an AGN or a TDE scenario
\cite{Sanchez-Saez_2024,Zhu_2025}.
The standard disc-collision model struggles
to explain even individual features, let alone their combination. Earlier
attempts appealed to stream--disc collisions for anomalies (1) and (2)
\cite{Hernandez-Garcia_2025b,Linial_2025}, and mass transfer or relativistic
orbital precession for anomaly (3) \cite{Chakraborty_2026}, but none provides a
complete account.

The MBHB model has been considered for Ansky before \cite{Chakraborty_2026},
since Ansky's host galaxy shows counter-rotating stellar components and gas,
which points to a past merger and supports the presence of an MBHB
\cite{Sanchez-Saez_2026}. However, the model includes only
kinematic Roemer delays, which fall orders of magnitude short of the observed
period derivative ($\dot{P}$) of the QPEs.  Here we show that a full model
which accounts for eccentricity evolution of a star driven by the Kozai--Lidov
mechanism indeed explains all four anomalies simultaneously.

\section*{Results}\label{sec2}

\begin{figure}[htbp]
    \centering
    \includegraphics[width=0.9\textwidth]{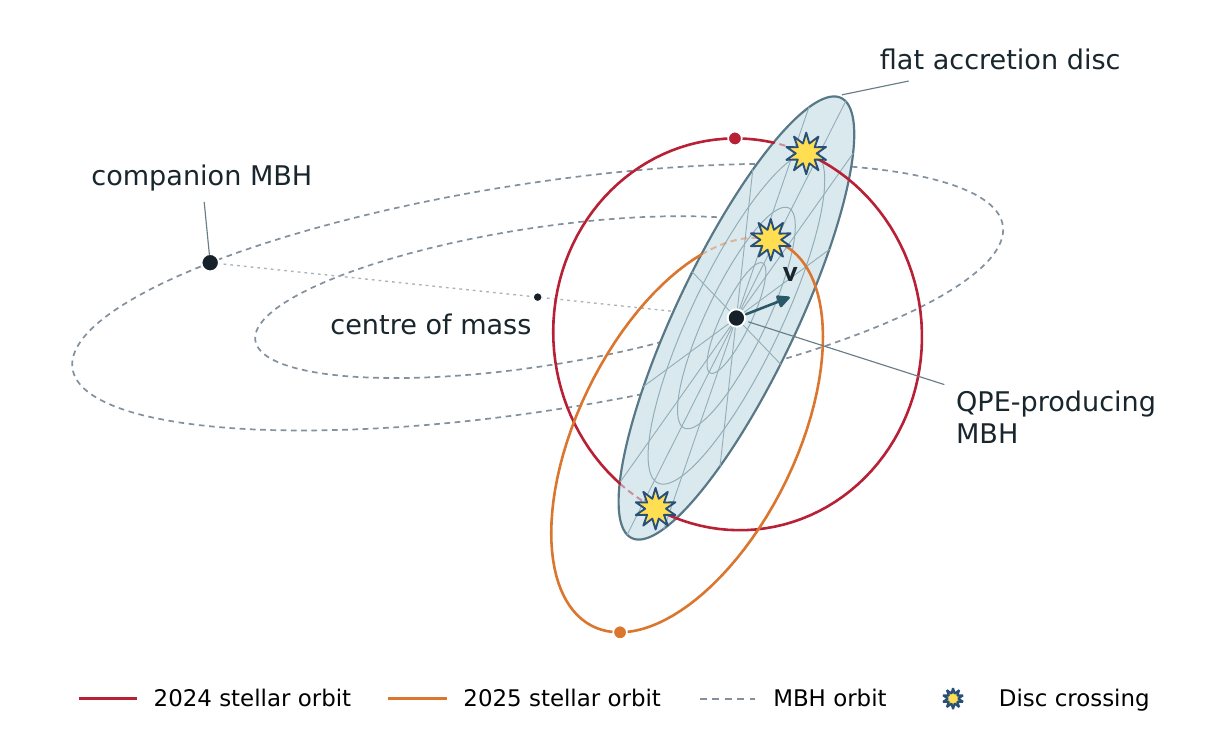}
    \caption{
    \textbf{Schematic illustration of the MBHB model for Ansky (not drawn to scale).}
A star orbits the more massive member of the MBHB and repeatedly collides with its accretion disc, likely formed by earlier mass transfer. The collisions produce the QPEs.
}
    \label{fig:QPE_SMBBH_schematic}
\end{figure}

The physical configuration of our MBHB-QPE model is shown in
Fig.~\ref{fig:QPE_SMBBH_schematic}. A star orbiting the central MBH repeatedly
collides with its accretion disc, while a companion MBH on a wider outer orbit
perturbs this inner MBH--star binary and drives Kozai--Lidov eccentricity oscillations.

\begin{figure}[htbp]
    \centering
    \includegraphics[width=0.9\textwidth]{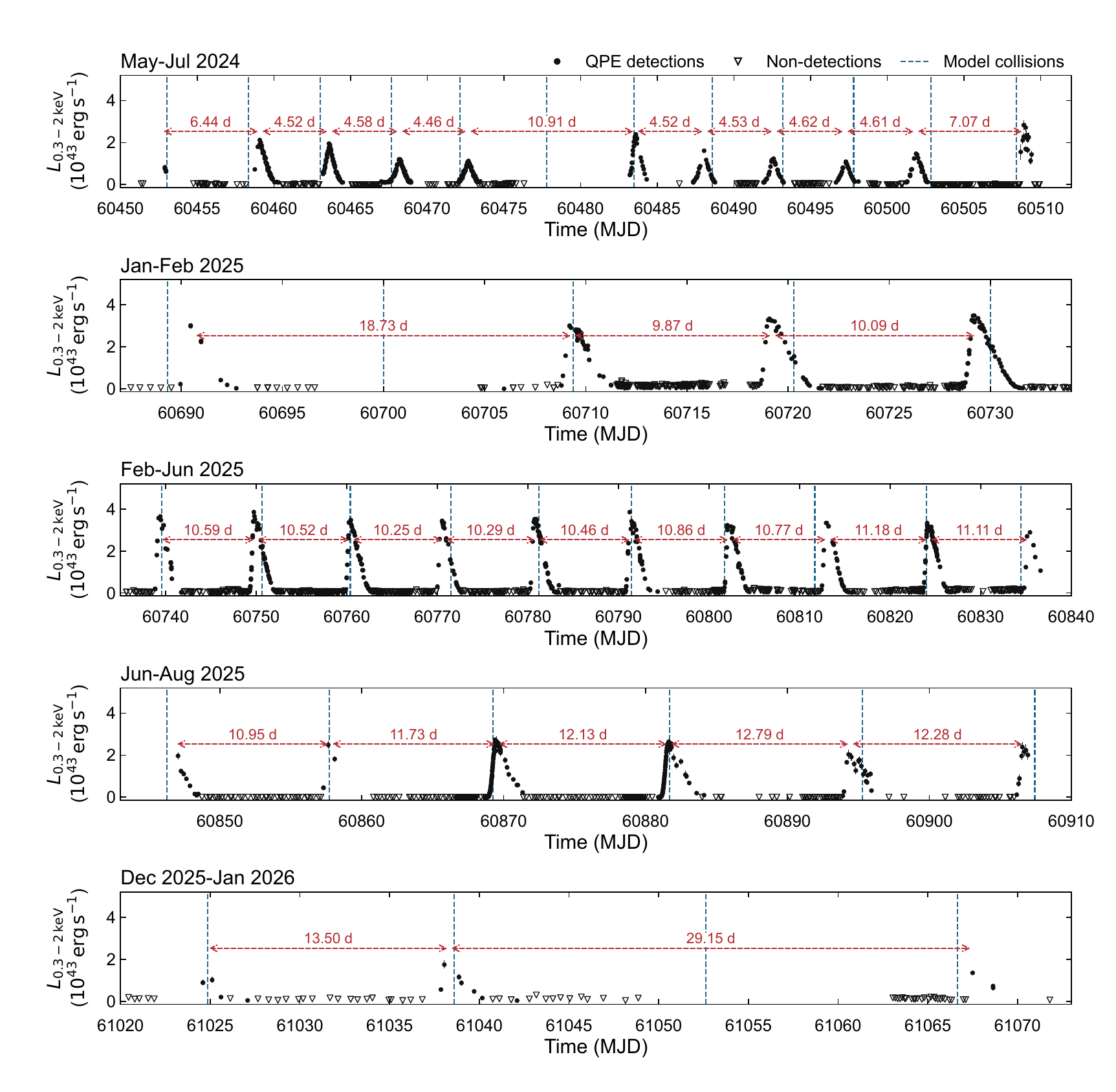}
    \caption{\textbf{Predicted versus observed QPE timing for five separate
    observing epochs from 2024 to 2026.} The scattered points show the
    observed QPE light curve \cite{Chakraborty_2026}, the triangles show non-detections, and the
    vertical dashed lines mark the star--disc collision times predicted by our
    model.}
    \label{fig:QPE_fit}
\end{figure}

Fig.~\ref{fig:QPE_fit} presents one viable timing solution from this model,
with key MBHB parameters given in Table~\ref{tab:SMBBH_parameters} (see Methods
``Three-body simulation'', ``Disc precession'' and ``Fitting QPE timing with a
three-body simulation'' for their derivation). Notice that the total mass of the MBHB
derived here is consistent with the mass estimated from the host-galaxy
properties \cite{Sanchez-Saez_2024}, and its semi-major axis is comparable to
those of the MBHB candidates identified in interrupted TDEs
\cite{Liu_2014,Shu_2020}.

According to the above timing solution, the QPEs arise from star--disc
collisions around the more massive member of the MBHB.
When the QPEs were first detected in 2024, the star
was on a nearly circular orbit ($e_0=0.04$) with a period of $9.82\,\mathrm{d}$,
corresponding to a semi-major axis of $699\,R_g$, where $R_g=GM_{\mathrm{QPE}}/c^2$. Its
orbital size is comparable to the disc size ($\sim10^3R_g$) inferred from Ansky's optical $g$-band
flux \cite{Hernandez-Garcia_2025a}, thereby permitting two collisions
per stellar orbit. The variation of the QPE recurrence times in 2024 is mainly due to
the fact that both the stellar orbit and the accretion disc are
inclined relative to the equatorial plane of the central spinning MBH, and hence are
precessing due to relativistic effects (Methods). It's worth noting that our timing model only considers a flat disc with a constant precession rate. 
Allowing the precession rate to evolve (see Methods, ``Fitting QPE timing
with a three-body simulation'') or accounting for a more complex disc
warp\footnote{While preparing this manuscript, an independent study appeared proposing a similar idea, but involving an intermediate-mass black hole colliding with a warped disk~\cite{Wang_Ansky_2026}} could further improve the timing fit.

\begin{table}[htbp]
\centering
\caption{\textbf{Physical parameters of the three-body system and precessing disc which produce the Ansky
QPEs.} The first two parameters, $a_{\rm in}$ and $a_{\rm out}$, are, respectively,
the semi-major axis of the inner binary which produces the QPEs and the
semi-major axis of the outer MBHB. The following three parameters,
$M_{\rm QPE}$, $M_{\rm com}$ and $M_{\star}$, denote the masses of the
QPE-producing central MBH, the companion MBH and the orbiting star.
The parameters $e_0$, $\omega_0$ and $i_0$ are the initial eccentricity in 2024,
argument of periapsis and inclination of the stellar orbit, with $i_0$
measured relative to the MBHB orbital plane. $\lambda_0$ is the initial mean anomaly of the MBHB orbit. $\zeta$ is a dimensionless parameter controlling the response of the
stellar orbit to mass transfer.
Four additional parameters are included to describe the precessing disc. $\theta_{\rm spin}$ is the tilt of the MBH spin axis relative to the MBHB angular-momentum axis. $\beta_d$ defines the angle between the disc normal and the MBH spin axis. $\varphi_{\rm{d,0}}$ and $P_{\rm prec}$ define the initial nodal phase and the nodal precession period of the disc, respectively.}
\label{tab:SMBBH_parameters}

\small
\setlength{\tabcolsep}{6pt}
\renewcommand{\arraystretch}{1.2}
\begin{tabular*}{\linewidth}{@{\extracolsep{\fill}}cccccc@{}}
\toprule
$a_{\rm in}\,(\mathrm{pc})$ &
$a_{\rm out}\,(\mathrm{pc})$ &
$M_{\rm QPE}\,(M_\odot)$ &
$M_{\rm com}\,(M_\odot)$ &
$M_\star\,(M_\odot)$ & $e_0$ \\
\midrule
$4.962\times10^{-5}$ & $1.9543\times10^{-4}$ &
$1.4833\times10^6$ & $9.002\times10^5$ & $3.96$ & $0.0389$ \\
\midrule
$\omega_0$ & $i_0$ & $\lambda_0$ & $\zeta$ & & \\
\midrule
$103.1^\circ$ & $76.37^\circ$ & $186.9^\circ$ & $0.79$ & & \\
\midrule
$\theta_{\rm spin}$ & $\beta_{\rm d}$ & $\varphi_{{\rm d},0}$ &
$P_{\rm prec}\,(\mathrm{d})$ & & \\
\midrule
$100.9^\circ$ & $17.8^\circ$ & $67^\circ$ & $28.24$ & & \\
\bottomrule
\end{tabular*}
\end{table}

The companion MBH has a smaller mass, about
$M_{\mathrm{com}}=9.002\times10^5\,M_\odot$.  Its outer orbital period is
$60.5\,\mathrm{d}$, only about 6.2 times the inner orbital period.  Therefore,
the outer binary strongly perturbs the inner one, leading to significant
deviations of the stellar orbit from regular Kozai--Lidov evolution. We find
that this irregular Kozai--Lidov evolution can account for all four peculiar
features of Ansky, which we now explain in detail.

\subsection*{Feature 1: recurrence time doubling}

The approximately twofold increase in the QPE recurrence time between the 2024
and 2025 observing epochs can be explained by an increase in the stellar
eccentricity during these epochs. Secular perturbations from the companion MBH
drive the stellar orbit from nearly circular in 2024 to substantially more
eccentric by 2025. As illustrated in Fig.~\ref{fig:QPE_SMBBH_schematic}, a
nearly circular orbit intersects the accretion disc twice per orbit, producing
two QPE flares, whereas a more eccentric orbit has its apocenter pushed beyond
the outer disc edge, leaving only one effective crossing per orbit, or two very
close collisions near the pericenter. The recurrence time therefore transitions
from approximately half the stellar orbital period to approximately one full
orbital period. Our three-body simulation (Methods: ``Three-body simulation'')
reproduces this transition: the predicted collision intervals increase from
approximately $4.5$--$6.5$ days in 2024 to $10$--$12$ days in 2025, in
excellent agreement with the observations (Fig.~\ref{fig:QPE_fit}).

\subsection*{Feature 2: QPE energy and single-eruption duration increase}

The substantial change in QPE energy and duration in 2025 can also be
attributed to the same eccentricity evolution. According to our timing
solution, the mean relative speed of star--disc collisions increases from
$0.05c$ in 2024 to $0.115c$ in 2025. Adopting $E_{\rm QPE}\propto v_{\rm
rel}^2$ \cite{Linial&Metzger_2023}, we find an increase in energy by a
factor of 5, which agrees with the observed fourfold increase in QPE energy
\cite{Hernandez-Garcia_2025b}. In addition, the QPEs observed later in 2025 are
less luminous than those observed from February through June, which is
consistent with the subsequent decline in eccentricity (as shown in
Fig.~\ref{fig:KL_mass_transfer}) and hence in collision speed in our
simulation.  Moreover, recent models suggest that QPEs arise not from direct
star--disc collisions, but from collisions with the stripped stellar debris
\cite{Linial_2025}. In this scenario, material on an eccentric orbit would become
more spatially extended, potentially explaining the longer QPE duration in 2025
(see Methods: ``Stream geometry on eccentric orbits'' for a more quantitative
discussion).

\subsection*{Feature 3: recurrence time increase in 2025}

\begin{figure}[htbp] \centering

    \includegraphics[width=0.85\textwidth]{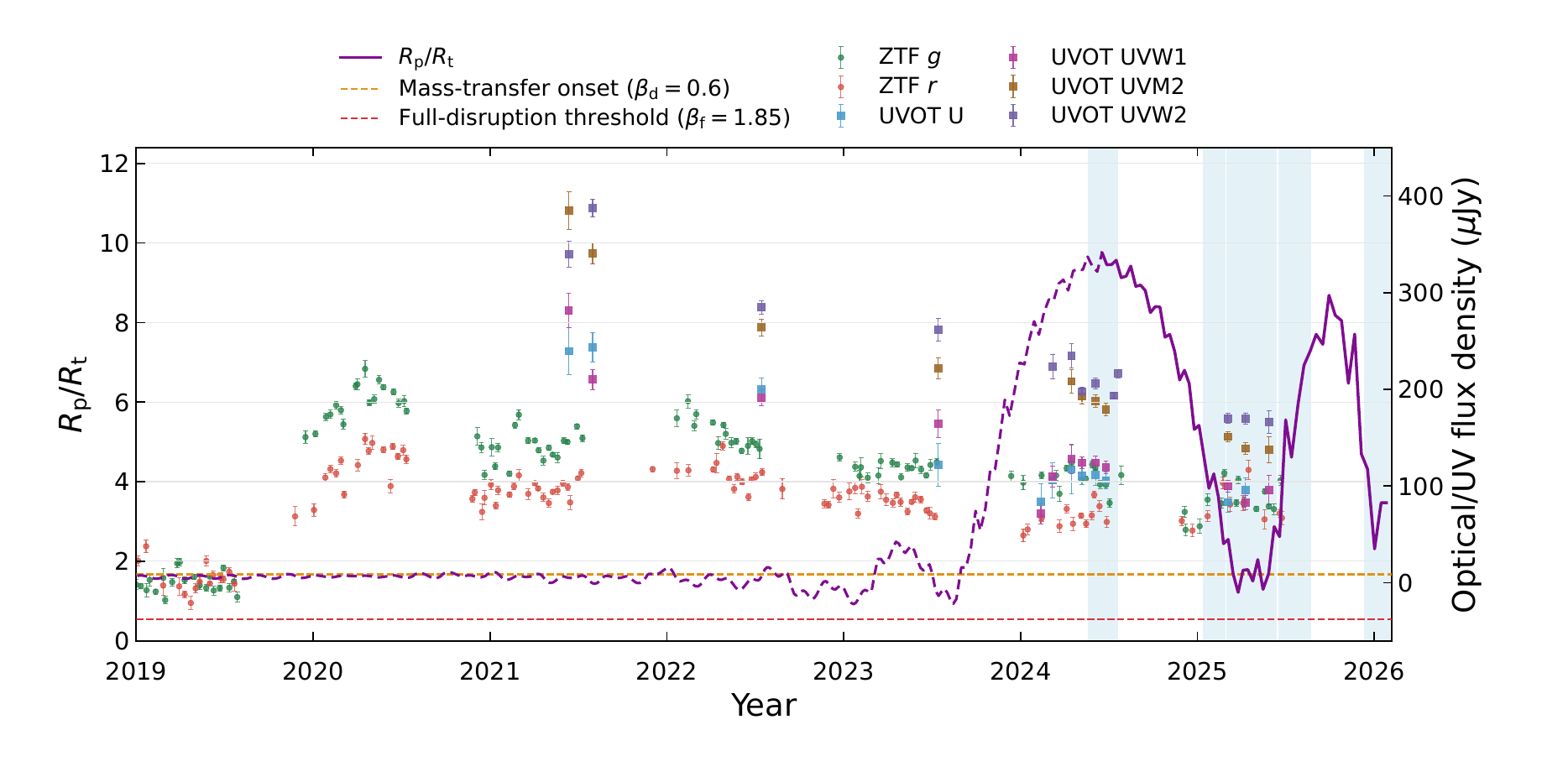}
    \caption{ \textbf{Evolution of the pericenter distance of the star in Ansky driven by a companion MBH, along with optical/UV variability.} The curve shows the ratio of the pericenter distance $R_p$ to the tidal radius $R_t$. The orange and
red horizontal dashed lines indicate the thresholds for mass
transfer ($\beta_d=0.6$) and complete tidal disruption
($\beta_t=1.85$), where $\beta=R_t/R_p$.
The shaded bands highlight the observing epochs of QPEs. The optical and UV data points are adopted from Ref.~\cite{Guo_2026}.} \label{fig:KL_mass_transfer}
\end{figure}

The same eccentricity evolution discussed in the previous two features can also
explain the increase in the QPE recurrence time during 2025.
This is because the Kozai--Lidov
mechanism changes the eccentricity of the stellar orbit while leaving its
semimajor axis nearly constant, producing brief phases in which the pericenter
distance is small enough for the star to overfill its Roche lobe.
Then, the transferred gas returns energy and angular momentum to the stellar
orbit \cite{Artymowicz&Lubow_1994}, with a net effect of increasing the
orbital period (see Methods, ``Mass transfer dynamics'').
As Fig.~\ref{fig:KL_mass_transfer} shows, from February through June 2025,
the star
fills its Roche lobe, corresponding to a threshold of $R_p/R_t
\approx 1.67$ ($\beta = R_t/R_p \approx 0.6$).
During this interval,
three pericenter passages strip a total of $0.11\,M_{\odot}$, or $2.8\%$ of the
stellar mass. Correspondingly, the orbital period increases by
approximately 4 days. Crucially, even at maximum eccentricity the pericenter
never reaches the full-disruption threshold, $R_p/R_t \lesssim 0.54$ ($\beta
\gtrsim 1.85$). The star therefore survives repeated high-eccentricity
excitations and continues to trigger QPEs, in contrast to earlier suggestions
that eccentricity excitation can directly disrupt the star \cite{Zeng_2026}.

\subsection*{Feature 4: stochastic optical variability}

Our model suggests that the same star may also account for the optical/UV
variability that preceded the QPEs. Mass transfer increases both the semi-major
axis and the eccentricity of the star (see Methods, ``Mass transfer dynamics''),
so integrating backward in time places the star on a more compact orbit. Our
three-body simulation, which includes the mass-transfer prescription, finds
that between 2019 and mid-2022 the star had $e\simeq0.4$ and $P_{\rm
orb}\simeq2$~d. Fig.~\ref{fig:KL_mass_transfer} shows that its pericentre in fact
lay close to the Roche-lobe overflow limit $R_p/R_t\approx1.67$, so the star transferred mass to the
MBH and produced the optical/UV variability observed from 2019 onwards. The
total stripped mass is about $1\,M_\odot$, roughly a quarter of the inferred
stellar mass $M_\star\simeq4\,M_\odot$, so the star survives. Unlike a TDE on
a parabolic orbit, whose light curve declines rapidly as $t^{-5/3}$
\cite{Zhu_2025}, this milder transfer from a bound star offers a more natural
explanation for both the unusually shallow optical decline ($p\approx-0.2$) and
the stochastic variability that persists for $\sim2000$~d. Only between
mid-2022 and mid-2023 did the orbit become active again, its pericentre
beginning to oscillate (Fig.~\ref{fig:KL_mass_transfer}), probably as a result
of runaway mass transfer \cite{Yao&Quataert_2026}. The expanding orbit then approached that of the
companion MBH, kick-starting the stronger Kozai--Lidov oscillations.

\section*{Discussion}\label{sec12}

In this work we have shown that the capture of a single star by one member of
an MBHB, and the subsequent perturbation of its orbit by the other member, can
explain all the peculiar features observed in the QPE source Ansky.  The star
started on a compact ($P_{\rm orb}\simeq2$~d), mildly eccentric orbit
($e\simeq0.4$), began transferring mass in 2019, and produced the optical/UV
variability seen until 2024. The transfer became
unstable in 2022--2023, which widened the orbit and raised its eccentricity,
strengthening the companion's tidal forcing. The subsequent Kozai--Lidov oscillations produced
the sequence observed from 2024. In 2024 the orbit was nearly circular, with
two disc crossings per orbital period of about $9$--$10$~d. By 2025 it was highly eccentric, with one
crossing per orbit, which doubled the recurrence time and made the eruptions
four times as energetic. The period then lengthened from 10 to 14 days due to
resumed mass transfer.

The period of the star points to such a compact
orbit ($\sim10^3R_g$) that it could only have arisen through capture via the Hills mechanism.
The delay of $\sim2000$~d between the onset of mass transfer in 2019 and the first
QPEs in 2024 probably reflects the viscous timescale (see $t_{\rm visc}$ in
Methods: ``Mass transfer dynamics'') for the disc to expand to the stellar orbit.

Because one star produces both the optical/UV variability from 2019 to 2024 and
the QPEs from 2024 to 2026, the occurrence probability of such a sequence is
higher than in scenarios that invoke separate triggers. To estimate how likely
such a system is, we use the Peters formula \cite{Peters_1964} to find a
GW inspiral time of $\sim2.6\times10^5$~yr for the MBHB.
Ref.~\cite{Cao_2025} found that MBHBs enhance both the feeding of stellar
binaries and their tidal separation by the Hills mechanism, raising the
QPE production rate to $10^{-6}$--$10^{-5}$~yr$^{-1}$. Integrating this rate
over the outer inspiral time yields $0.3$--$3$ captures, so the formation of
such a system is likely even though the MBHB lives for only
$\sim2.6\times10^5$~yr. The star's own inspiral time is $\sim4.3\times10^8$~yr,
long enough for it to have been captured before the binary hardened, further
increasing the chance that it resides in the sub-milliparsec MBHB.

The 2024 QPEs require a nearly circular orbit ($e\sim0.05$), whereas the
2025--2026 QPEs require $e\gtrsim0.6$, so these epochs sample two extremes of
the eccentricity evolution. Follow-up observations could catch Ansky at
intermediate eccentricity, when the two disc crossings per orbit are unevenly
spaced and the recurrence intervals alternate between long and short, with
larger luminosity variations and possibly overlapping flares.  Toward the end
of our simulations for the 2025--2026 epoch, the three-body evolution becomes
increasingly chaotic, likely because the inner orbit has grown large. This
chaos may cause abrupt period changes, which would be difficult to produce
without a massive companion and would further support the MBHB model.

The MBHB's GW signal ($h_c\simeq6.1\times10^{-19}$ at
$3.7\times10^{-7}$~Hz) lies below the sensitivity of pulsar timing arrays and
LISA \cite{Robson_2019}. The inner, QPE-producing binary may nevertheless
become detectable by LISA at late evolutionary stages, when its orbital period
shrinks to hours, either as a resolved source or, if such systems are common,
as part of the stochastic background \cite{Chen_2022,Black_2026}. Discovering
more QPEs of this kind would therefore provide targets for multi-messenger
observations.

Several caveats remain. We assume the star stays in equilibrium under a simple
mass--radius relation, whereas repeated mass transfer, star--disc collisions
and tidal heating can drive it out of equilibrium \cite{Yao_2025,Liu_2025},
changing the stripped mass per passage. We also assume that the disc structure
and precession period remain unchanged; a recently formed disc may evolve
rapidly, adding variability to both the timing and the energies of the QPEs.

Nevertheless, if this interpretation is correct, QPE timing provides a new
probe of otherwise hidden MBHBs. Irregular QPE timing in other sources may also
point to MBHBs. eRO-QPE1 usually shows stable recurrence consistent with a
nearly circular orbit and a precessing disc \cite{Chakraborty_2025}, but some
epochs show large variations and overlapping flares that suggest eccentric
orbits \cite{Chakraborty_2024}. Such eccentricity evolution is unlikely without
perturbation from another MBH. Sustained monitoring and modelling of QPEs,
especially the irregular ones, should therefore be pursued.

\section*{Methods}\label{sec11}

\subsection*{Orbital eccentricity in 2024}

We first fit the 2024 QPE timing data using the open-source code QPE-FIT
\cite{Chakraborty_2025}, without incorporating a companion MBH. QPE-FIT can
account for the erratic timing behavior of QPEs by combining a geodesic around an
MBH with an inclined, precessing accretion disc. We considered two scenarios:
one with a near-circular orbit with $0<e<0.2$, and the other with a highly
eccentric orbit with $0.7<e<0.9$. To model the high-eccentricity case more
accurately, we use a full Kerr geodesic from KerrGeoPy \cite{Park_2024} rather
than the post-Newtonian approximation implemented in QPE-FIT. The near-circular
orbit produces two QPEs per period ($P_{\rm orb}\simeq10\,\mathrm{d}$), while
the high-eccentricity orbit produces only one at the pericentre, to be
consistent with the non-detection of alternating long and short QPE intervals.

\begin{figure}[htbp]
    \centering
    \includegraphics[width=0.9\textwidth]{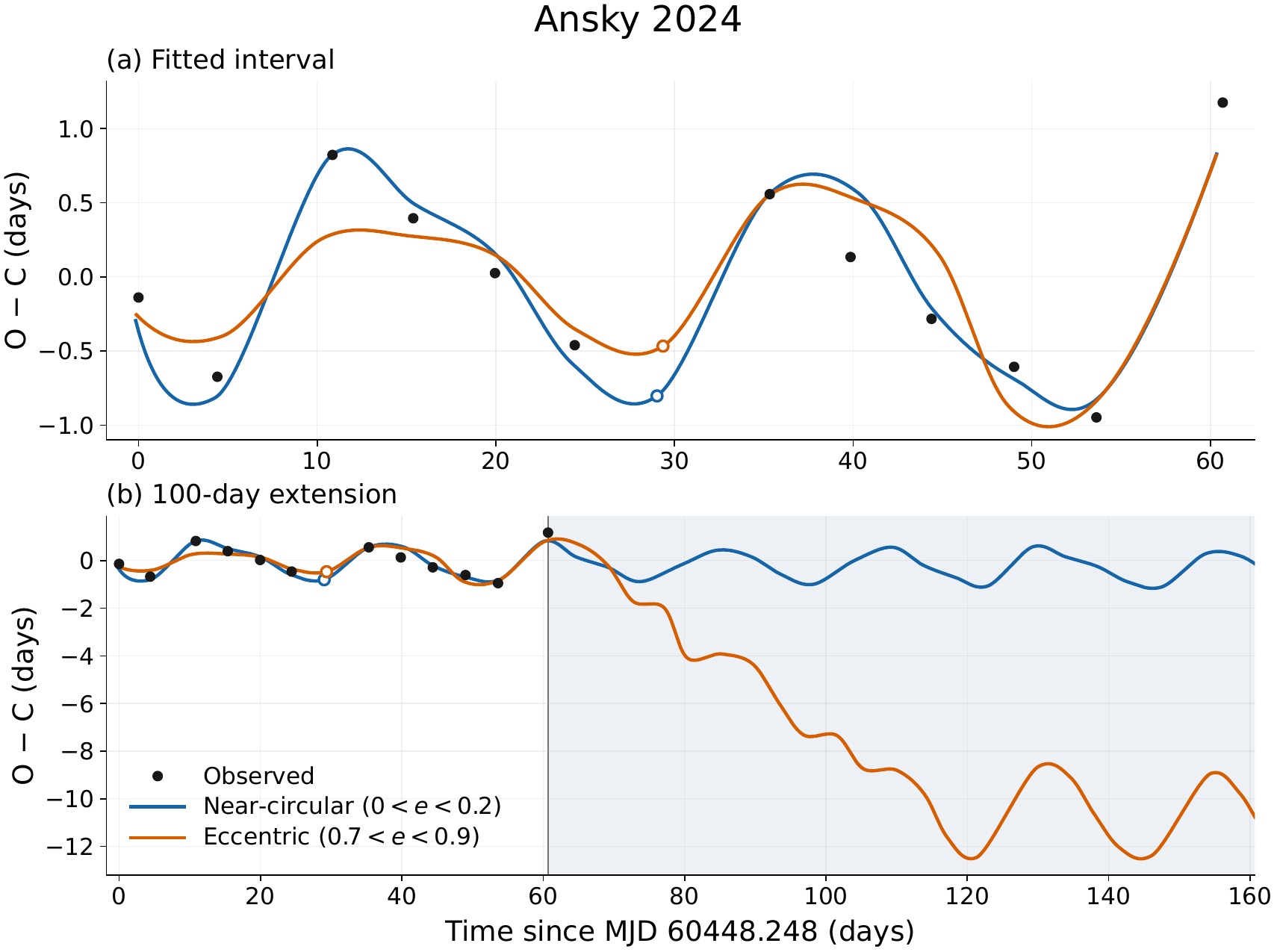}
    \caption{
    \textbf{QPE timing fit with near-circular (blue) and eccentric (orange) stellar orbits.} The black dots in both panels are
generated from the luminosity peaks of real observational data.}
    \label{fig:Ansky_2024_O-C}
\end{figure}

The near-circular and highly eccentric models yield best-fit residuals of
$0.19\,\mathrm{d}$ and $0.29\,\mathrm{d}$, respectively
(Fig.~\ref{fig:Ansky_2024_O-C}, top panel). This difference alone is
inconclusive, but we evolve both models for another $100\,\mathrm{d}$. Only the
near-circular model maintains the observed 25-day modulation
(Fig.~\ref{fig:Ansky_2024_O-C}, bottom panel).  The highly eccentric model
quickly produces erratic timing, suggesting that its initial agreement is
coincidental.  Therefore, we conclude that the 2024 timing pattern is more
naturally explained by a near-circular stellar orbit interacting with a
precessing disc than by a highly eccentric orbit.

\subsection*{Stream geometry on eccentric orbits}

Earlier studies suggest that QPEs are produced not by direct star--disc
collisions, but by streams ram-pressure stripped from the star during such
collisions \cite{Linial_2025,Hernandez-Garcia_2025b,Yao_2026}.
For example, in the model presented in Ref.~\cite{Linial_2025},
each collision produces a blob that expands homologously from the star
with a radial velocity $v_i(m)=v_{\rm
ej}r_i(m)/r_{\rm H}$, where $r_i(m)$ is the initial radius enclosing mass $m$,
$v_{\rm ej}$ is the characteristic ejection speed and $r_{\rm H}$ the
stellar Hill radius.
The ejecta rapidly escape the Hill sphere and
then move ballistically under the MBH's gravity.

According to this model, at the onset of ballistic
motion, a particle displaced from the star by $\boldsymbol{\xi}_i$ has the
following MBH-frame position and velocity:
\begin{equation}
\mathbf{r}_{i,0} = \mathbf{r}_{\star} + \boldsymbol{\xi}_i,
\qquad
\mathbf{v}_{i,0} = \mathbf{v}_{\star}
+ \frac{v_{\rm ej}}{r_{\rm H}}\,\boldsymbol{\xi}_i
+ \boldsymbol{\Omega}_{\star} \times \boldsymbol{\xi}_i,
\end{equation}
where $\boldsymbol{r}_*$ and $\boldsymbol{v}_*$ are the position and velocity
vectors of the star relative to the QPE-producing MBH, and
$\boldsymbol{\Omega}_{\star}$ is its instantaneous orbital angular velocity.
For the three terms describing the velocity of the test particle, the first
translates the mass ejecta with the star, the second term gives the outward
expansion in the corotating frame of the star, and the final one accounts for
the rotation of the previous frame.

We extend the above model to eccentric orbits, to determine how eccentricity
affects stream geometry and flare duration. We assume four eccentricities,
$e=0,0.3,0.6,0.9$. Given an eccentricity, we use a Sobol sequence to sample
test particles uniformly within a sphere of radius $r_{\rm H}$
\cite{Sobol_1967} around the star, assigning each particle an initial velocity
according to its radial coordinate $r_i(m)$. The ballistic evolution begins at
$t_{\rm H}=r_{\rm H}/v_{\rm ej}$, the time required for the ejecta to leave the
Hill sphere. Then, we evolve each particle's trajectory in the gravitational
potential of the MBH until the star collides with the disc again.  We also
consider two limiting star--disc orientations: one with the orbital major axis
perpendicular to the disc plane and the other with it parallel to the plane.

\begin{figure}[htbp]
    \centering
    \includegraphics[width=0.9\textwidth]{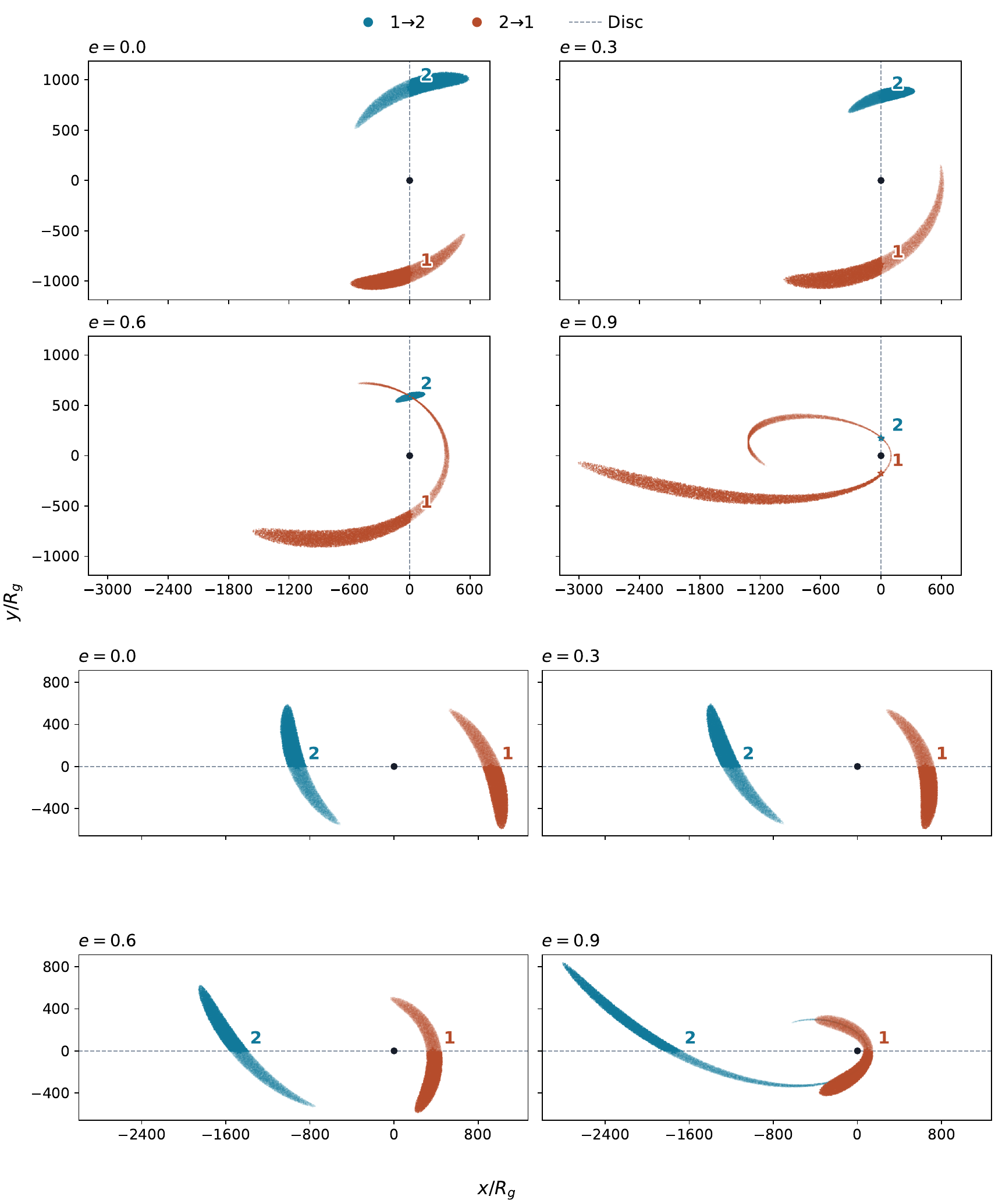}
    \caption{
    \textbf{Dependence of the stream geometry on the orbital eccentricity of the star.}
The star moves counterclockwise in the plane of the figure, while the disc
(indicated by the dashed line) is perpendicular to this plane. In the upper
four panels, the major axis of the stellar orbit is perpendicular to the disc
plane (indicated by the dashed line); in the lower four panels, it is parallel. Labels 1 and 2 mark the two
star--disc collision sites.
}
    \label{fig:eccentric_stream_geometry}
\end{figure}

Fig.~\ref{fig:eccentric_stream_geometry} shows the resulting stream geometries.
The most prominent feature is that the streams become more elongated as the orbital eccentricity increases.
This provides a qualitative explanation for the longer single-QPE durations  observed in
2025. To further
quantify this effect, we calculate the time required for the central $50\%$ of
each stream to cross the disc, with the results listed in
Table~\ref{tab:stream_collision_duration}. Indeed, the stream-crossing durations
increase with eccentricity, and they are consistent with the QPE durations of
$\sim1\,\mathrm{d}$ in 2024 and $\sim3\,\mathrm{d}$ in 2025.
Another interesting feature revealed by Table~\ref{tab:stream_collision_duration} is that
one stream crosses the disc over a substantially
shorter interval than the other if the orbital eccentricity is high.
This asymmetry provides additional support
for the occurrence of only one QPE flare per orbit in 2025, when the orbital eccentricity is high.

\begin{table}[tbp]
\centering
\caption{Time over which the central 50\% of the debris mass crosses
the disc, measured in days.}
\label{tab:stream_collision_duration}
\begin{tabular}{ccccc}
\toprule
& \multicolumn{2}{c}{Major axis perpendicular to the disc}
& \multicolumn{2}{c}{Major axis parallel to the disc} \\
\cmidrule(lr){2-3}
\cmidrule(lr){4-5}
$e$
& $1\rightarrow2$
& $2\rightarrow1$
& $1\rightarrow2$
& $2\rightarrow1$ \\
\midrule
0.0 & 0.738 & 0.737 & 0.738 & 0.738 \\
0.3 & 0.390 & 1.194 & 0.994 & 0.567 \\
0.6 & 0.140 & 1.898 & 1.509 & 0.434 \\
0.9 & 0.011 & 4.418 & 4.639 & 0.315 \\
\bottomrule
\end{tabular}
\end{table}

\subsection*{Three-body simulation}

\begin{figure}[htbp]
    \centering
    \includegraphics[width=0.9\textwidth]{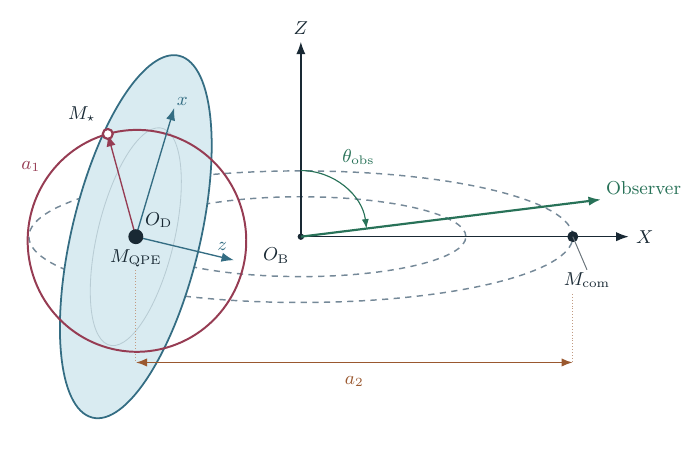}
    \caption{
    \textbf{Coordinate system for our three-body simulation.} The origin
($O_B$) is at the center of mass of the MBHB, with the $X-Y$ plane aligned
with its orbital plane. The disc is described in the $(x,y,z)$ frame,
whose $(x,y)$ plane coincides with the disc plane. The observer lies
at an angle $\theta_{\rm obs}$ from the $Z$ axis.}
    \label{fig:simulation_setup}
\end{figure}

Fig.~\ref{fig:simulation_setup} shows the coordinates used in our three-body simulations.
We assume a circular outer MBHB orbit, so its longitude of the ascending
node does not need to be specified. Because a circular orbit is axisymmetric
about the $Z$-axis, we set the initial longitude of the ascending node of the inner
orbit to zero without loss of generality. We also fix the initial mean
anomalies of the inner QPE binary, whose values do not
affect the outcome. The stellar orbit and the disc are both centered on the more massive
MBH, and both are inclined relative to the orbital plane of the MBHB. In
summary, the parameters describing the three-body system are
\begin{equation}
    \vec{\xi}_{\rm MBHB}=\{a_{\rm in},a_{\rm out},M_\mathrm{QPE},M_{\rm{com}},M_*,e_0,\omega_0,i_0,\lambda_0,\zeta,t_0,\theta_{\rm{obs}}\},
    \label{eq:parameters}
\end{equation}
and their meanings are given in Table~\ref{tab:SMBBH_parameters}.

Although the three-body model contains twelve parameters in total, the
parameter space is far more constrained than this number suggests.  First, ten
of these parameters describe the initial conditions of a hierarchical triple,
and most are anchored by independent observations or physical requirements. The
mass of the central MBH is fixed near $10^6\,M_{\odot}$ by host-galaxy
measurements \cite{Sanchez-Saez_2024}; the outer orbit must remain circular and
sufficiently wide to satisfy the hierarchical triple condition; and the star
must survive repeated pericenter passages without being fully disrupted, which
restricts the semimajor axis, initial orbital eccentricity, and initial
inclination relative to the MBHB plane to a narrow range. Second, the
three-body dynamics are chaotic and highly sensitive to the initial conditions,
so that small changes in these parameters produce large phase offsets in the
predicted QPE times.  This sensitivity means that the model cannot be tuned
freely. Third, the same parameter set must reproduce all four anomalies across
three observing epochs, rather than each feature being fitted independently.

We then use the REBOUNDx package with its IAS15 integrator
\cite{Rein_2012,Rein_2015} to simulate the dynamical evolution of the
three-body system. IAS15 is a high-order adaptive integrator designed for
accurate long-term integrations and has been shown to reproduce Kozai--Lidov
cycles accurately, including in high-eccentricity regimes.  General
relativistic corrections and the non-conservative forces associated with mass
transfer are also implemented through this package \cite{Rein_2020}.

In particular, we include the first post-Newtonian (1PN) correction to account for
relativistic apsidal precession of the inner orbit, which competes with the
Kozai--Lidov torque from the companion MBH. When the 1PN precession timescale
is shorter than or comparable to the Kozai--Lidov timescale, the coherent
secular evolution that drives eccentricity growth can be quenched
\cite{Blaes_2002,Naoz_2016}. Because the apsidal precession rate increases with
eccentricity, this quenching limits the maximum eccentricity and allows the
star to avoid complete tidal disruption.

\subsection*{Mass transfer dynamics}

Mass transfer occurs when the stellar orbit is excited to sufficiently high eccentricities.
We characterize the encounter by the penetration factor
$\beta=R_t/R_p$, where $R_p$ is the pericenter distance and
$R_t=R_*(M_{\rm{QPE}}/M_*)^{1/3}$ is the tidal radius, with mass transfer
typically occurring for $\beta\gtrsim0.5$. The stripped mass is estimated from
the fitting formulae of Ref.~\cite{Guillochon_2013},
\begin{align}
\Delta M_* &= C_{\gamma} M_*, \label{eq:delta-m}\\
C_{5/3} &= \exp\left[
\frac{3.1647 - 6.3777\beta + 3.1797\beta^2}
{1 - 3.4137\beta + 2.4616\beta^2}
\right],
\qquad 0.5 \leq \beta \leq 0.9, \label{eq:c-5-3}\\
C_{4/3} &= \exp\left[
\frac{12.996 - 31.149\beta + 12.865\beta^2}
{1 - 5.3232\beta + 6.4262\beta^2}
\right],
\qquad 0.6 \leq \beta \leq 1.85, \label{eq:c-4-3}
\end{align}
where $\gamma=5/3$ and $\gamma=4/3$ correspond to polytropic indices for
low-mass convective and more centrally concentrated radiative stars,
respectively. For simplicity, we adopt $\gamma=5/3$ for $M_*<0.3M_{\odot}$ and
$\gamma=4/3$ for $M_*>0.3M_{\odot}$, an approximate treatment of the transition
in stellar structure. Therefore, using the pericenter distance from our
three-body simulation, we calculate the stripped mass according to the above
equations, and we update the stellar mass and radius using the main-sequence
scaling relation $R_*\propto M_*^{0.8}$ \cite{Tout_1996,Hurley_2000}. The
updated values allow a new $\beta$ and $\Delta M_*$ to be computed for the next
passage.

Mass transfer affects not only the stellar structure but also the stellar orbit around the MBH through
fractional changes in orbital period and eccentricity. We compute these changes for each stripping event as follows \cite{Sepinsky_2007, Sepinsky_2009}
\begin{equation}
    \frac{\Delta P_{\mathrm{orb}}}{P_{\mathrm{orb}}}\approx 3\zeta \frac{\Delta M_*}{M_*}\frac{1+e}{1-e}, \label{eq:Delta_period}
\end{equation}
\begin{equation}
    \Delta e\approx2\zeta\frac{\Delta M_*}{M_*}(1+e), \label{eq:Delta_eccentricity}
\end{equation}
where $\zeta$ encodes the fraction of angular momentum carried by the
transferred stream that is returned to the stellar orbit. In extreme mass-ratio
systems, roughly half of the mass may escape through the outer Lagrangian point
(L2), leading to $\zeta\approx0.5$ \cite{Linial&Sari_2017,Linial&Sari_2023}.
Given the uncertainty in $\zeta$, we treat it as a free parameter when fitting
the QPE timings.

Although mass stripping occurs over a short interval, the resulting changes in
orbital period and eccentricity, $\Delta P_{\rm orb}$ and $\Delta e$, should
occur gradually, over a timescale comparable to the viscous expansion timescale
of the stripped mass. To model this effect, we assume that the transferred
material forms an accretion disc at radius $R_{\rm circ}$, which returns
angular momentum to the orbit over the viscous timescale $t_{\rm visc}$
defined as \cite{Shakura&Sunyaev_1973}
\begin{equation}
    t_{\rm visc}\simeq 105\,\mathrm{d}
    \left(\frac{\alpha}{0.1}\right)^{-1}
    \left(\frac{H/R}{0.1}\right)^{-2}
    \left(\frac{M_{\rm QPE}}{10^{6}\,M_\odot}\right)
    \left(\frac{R_{\rm circ}}{150\,R_g}\right)^{3/2}.
\end{equation}
This equation also indicates that mass transfer is unlikely to power individual QPE eruptions, but instead may contribute to longer-term variability. We then define the rates of change of the orbital period and eccentricity as $\dot{P}_{\rm orb}=\Delta P/t_{\rm visc}$ and $\dot{e}=\Delta e/t_{\rm visc}$. To incorporate this back-reaction into our three-body integration, we introduce an effective non-conservative acceleration calibrated to reproduce the secular changes in Eqs.~\ref{eq:Delta_period} and \ref{eq:Delta_eccentricity}. An acceleration of the form \cite{Burns_1976,Rein_2020}
\begin{equation}
    \vec{a}=\frac{\dot{P}_{\rm{orb}}}{3P_{\rm orb}}\vec{v}-\frac{2\dot{e}}{G(M_{\rm{QPE}}+M_*) ae(1-e^2)}(\vec{r}\cdot\vec{v})[(\vec{r}\times\vec{v})\times\vec{v}]
\end{equation}
reproduces these changes, where $\vec{r}$ and $\vec{v}$ are the relative
position and velocity between the star and the central MBH, and $\dot{P}_{\rm
orb}$ and $\dot{e}$ are updated every orbital period. This prescription
captures the orbital evolution induced by mass transfer, while its continuous
form avoids artificial discontinuities in the numerical integration.

\subsection*{Disc precession}

In addition to three-body dynamics and mass transfer, we include an inclined, precessing accretion disc to account for the QPE timing \cite{Franchini_2023,Chakraborty_2025,Zhang_2026}. We describe the precessing disc using four free parameters:
\begin{equation}
    \vec{\xi}_{\rm disc}=\{\theta_{\mathrm{spin}},\beta_{\mathrm{d}},\varphi_{\mathrm{d,0}},P_{\rm prec}\}
\end{equation}
where $\theta_{\rm spin}$ is the inclination of the spin axis of the QPE-producing MBH
relative to the MBHB orbital angular momentum,
$\beta_{\rm d}$ is the angle between the disc normal and the spin axis,
$\varphi_{\rm d,0}$ is the initial nodal phase of disc precession about
the spin axis, and $P_{\rm prec}$ is
the disc precession period.

The best-fit precession period is $P_{\rm prec}\approx28.24\,\rm{d}$, and we now show that
it is consistent with Lense--Thirring (LT) precession.
Theoretically, the LT precession frequency at radius $R$ is approximately
\begin{equation}
\Omega_{\mathrm{LT}}(R)
=
\frac{c^3}{2GM_{\mathrm{QPE}}}
\frac{
4\chi\left(\frac{R}{R_g}\right)^{-3/2}
-
3\chi^{2}\left(\frac{R}{R_g}\right)^{-2}
}{
\left(\frac{R}{R_g}\right)^{3/2}+\chi
},
\label{eq:exact_LT_frequency}
\end{equation}
where $\chi$ is the dimensionless spin of the central MBH and $c$ is the speed of light \cite{Stone_2012,Franchini_2016,Zanazzi_2019}.
The rigid precession frequency of the whole disc, $\Omega_p$, is the angular-momentum-weighted average of $\Omega_{\mathrm{LT}}(R)$ across the disc,
\begin{equation}
\label{eq:disc_precession_frequency}
\Omega_p
=
\frac{
\displaystyle
\int_{R_{\mathrm{ISCO}}}^{R_{\mathrm{out}}}
\Omega_{\mathrm{LT}}(R)\,L(R)\,2\pi R\,\mathrm{d}R
}{
\displaystyle
\int_{R_{\mathrm{ISCO}}}^{R_{\mathrm{out}}}
L(R)\,2\pi R\,\mathrm{d}R
},
\end{equation}
where $R_{\mathrm{ISCO}}$ denotes the radius of the innermost stable circular
orbit and $R_{\mathrm{out}}$ is the disc outer radius, fixed at $1100\,R_g$
by observation \cite{Hernandez-Garcia_2025a}. The angular momentum per unit disc area is
$L(R)=\Sigma(R)\Omega(R)R^2$, where $\Omega(R)$ is the local orbital angular
frequency.

To reproduce the fitted precession period $P_{\rm prec}\approx28.24\,\rm{d}$
from QPE timing, we find that the MBH spin should be approximately
$\chi\simeq0.98$ for a disc with a surface density profile $\Sigma\propto
R^{-1}$. Interestingly, this profile is expected for a newly formed, evolving
disc but not a standard AGN disc. QPE timing thus provides indirect constraints on the
black hole spin and the disc surface density profile.

It is worth noting that
disc precession competes with the alignment of the accretion disc with the MBH equatorial plane. For a disc with an outer radius $R_{\rm out}$, the alignment timescale can be approximated by \cite{Bate_2000}
\begin{equation}
t_{\rm align}\simeq68.4\,\mathrm{d}
\left(\frac{\alpha}{0.01}\right)^{-1}
\left(\frac{H/R}{0.3}\right)^2
\left(\frac{P_{\rm prec}}{25\,\mathrm{d}}\right)^2
\left(\frac{M_{\rm QPE}}{10^6\,M_\odot}\right)^{-1}
\left(\frac{R_{\rm out}/R_g}{1100}\right)^{-3/2}.
\label{eq:disc_alignment_timescale}
\end{equation}
This equation indicates that sustaining rapid precession with a period of
$P_{\rm prec}$ requires a geometrically thick accretion disc and/or a small
viscosity parameter.

\subsection*{Fitting QPE timing with a three-body simulation}

The above model (including three-body dynamics, mass transfer and disc precession)
provides both the stellar trajectory and the disc orientation. We obtain the QPE
occurrence times by identifying their intersections. Following
Ref.~\cite{Chakraborty_2025}, we locate collision times from the zeros of the
star--disc distance $D(t)$ and correct them for Shapiro and Roemer delays.

We then use this model to
fit the joint data from 2024 to 2026. Besides the simulation start time $t_0$ for the 2024 epoch,
a relative offset $\Delta t$ is needed for the 2025--2026 epoch to account for unmodeled
physical processes such as orbital energy loss through the collisions (see discussion later).
Therefore, for a given set of model parameters
$\xi$, let $\tau_{i,y}(\xi)$ denote the star--disc collision time assigned
to the $i$th collision during epoch $y$, measured from the start of the
simulation. The predicted QPE peak times are then
\begin{equation}
t^{\rm pred}_{i,y}=
\begin{cases}
t_0+\tau_{i,2024}(\xi), & y=2024,\\
t_0+\tau_{i,y}(\xi)+\Delta t, & y\in\{2025,2026\}.
\end{cases}
\end{equation}
These predictions are compared directly with the observed QPE peak times $t_{i,y}^{\rm obs}$.
Following Ref.~\cite{Zhou_2025b}, we introduce an intrinsic timing scatter $\sigma_{\rm int}$
to account for the uncertainty between a star--disc collision and the corresponding light-curve peak. Defining the residual $r_{i,y}=t^{\rm pred}_{i,y}-t^{\rm obs}_{i,y}$, the log-likelihood for a given $\xi$ is
\begin{equation}
\ln\mathcal{L}
=-\frac{1}{2}\sum_y\sum_i
\left[
\frac{r_{i,y}^{2}}{\sigma^{2}}+\ln(2\pi \sigma^{2})
\right],
\qquad
\sigma^{2}=\sigma_0^{2}+\sigma_{\rm int}^{2},
\end{equation}
where $\sigma_0$ is the measurement uncertainty, approximately $0.1\,\mathrm{d}$ for Ansky~\cite{Chakraborty_2026}.

To simplify the fit, we initialize $M_{\rm QPE}$ near
$10^6\,M_{\odot}$~\cite{Sanchez-Saez_2024}, and fix $\theta_{\rm obs}=0$ because we find that leaving it
free does not improve the fit. We restrict the relative timing offset to
$|\Delta t|\leq30\,\mathrm{d}$ and the intrinsic timing scatter to
$\leq1.0\,\mathrm{d}$. The complete fit comprises 17 parameters
(Table~\ref{tab:model_parameter_domains}), ten for the three-body and
mass-transfer dynamics, four for the disc structure, and three for the
temporal phase and intrinsic timing scatter. When mapping disc crossings onto
QPE times, we treat pairs of pericenter crossings as a single eruption at their
midpoint, because their separation is mostly shorter than the
$\sim3\,\mathrm{d}$ QPE duration and the two flares would merge. Rather than
starting the MCMC from a wide prior, we first identify a plausible region of
parameter space by requiring that (i) the inner orbit evolves from nearly
circular in 2024 to eccentric in 2025 and (ii) the recurrence time increases
from 10 to 14 days.

\begin{table}[htbp]
\centering
\caption{Definitions and uniform priors of the 17 fitted parameters.
}
\label{tab:model_parameter_domains}
\small
\setlength{\tabcolsep}{4pt}
\renewcommand{\arraystretch}{1.2}
\begin{tabular}{@{}p{0.12\linewidth}p{0.25\linewidth}
                  p{0.08\linewidth}>{\raggedright\arraybackslash}p{0.44\linewidth}@{}}
\toprule
Parameter & Prior & Unit & Description \\
\midrule
\multicolumn{4}{@{}l}{\textit{Three-body dynamics and mass transfer}} \\
\addlinespace
$a_{\rm in}$ & $(4.0,\,6.2)\times10^{-5}$ & pc & Initial stellar-orbit semi-major axis \\
$a_{\rm out}$ & $(1.4,\,2.6)\times10^{-4}$ & pc & Separation of the circular MBHB \\
$M_{\rm QPE}$ & $(1.0,\,2.0)\times10^{6}$ & $M_\odot$ & Mass of the QPE-producing MBH \\
$M_{\rm com}$ & $(0.8,\,1.0)\times10^{6}$ & $M_\odot$ & Companion MBH mass \\
$M_\star$ & $(1,\,5)$ & $M_\odot$ & Initial stellar mass \\
$e_0$ & $(0.03,\,0.15)$ & -- & Initial stellar-orbit eccentricity \\
$\omega_0$ & $(0,\,180)$ & deg & Initial argument of periapsis \\
$i_0$ & $(50,\,89)$ & deg & Initial stellar-orbit inclination relative to the MBHB plane \\
$\lambda_0$ & $[0,\,360)$ & deg & Initial mean anomaly of the circular MBHB \\
$\zeta$ & $(0.15,\,0.85)$ & -- & Orbital response parameter for mass transfer \\
\midrule
\multicolumn{4}{@{}l}{\textit{Disc orientation and prescribed precession}} \\
\addlinespace
$\theta_{\rm spin}$ & $[0,\,180]$ & deg & Spin-axis tilt relative to the MBHB angular-momentum axis \\
$\beta_{\rm d}$ & $(0,\,20)$ & deg & Angle between the disc normal and the MBH spin axis \\
$\varphi_{{\rm d},0}$ & $[0,\,360)$ & deg & Initial phase of disc precession about the spin axis \\
$P_{\rm prec}$ & $(6,\,90)$ & d & Period of the imposed disc precession \\
\midrule
\multicolumn{4}{@{}l}{\textit{Timing offsets and intrinsic scatter}} \\
\addlinespace
$t_0$ & $(60400,\,60500)$ & MJD & Simulation starting time \\
$\Delta t$ & $(-30,\,30)$ & d & Additional timing shift of the 2025--2026 epoch relative to 2024 \\
$\sigma_{\rm int}$ & $(0,\,1)$ & d & Intrinsic Gaussian timing scatter \\
\bottomrule
\end{tabular}
\end{table}

\begin{figure}[htbp]
    \centering
    \includegraphics[width=0.9\textwidth]{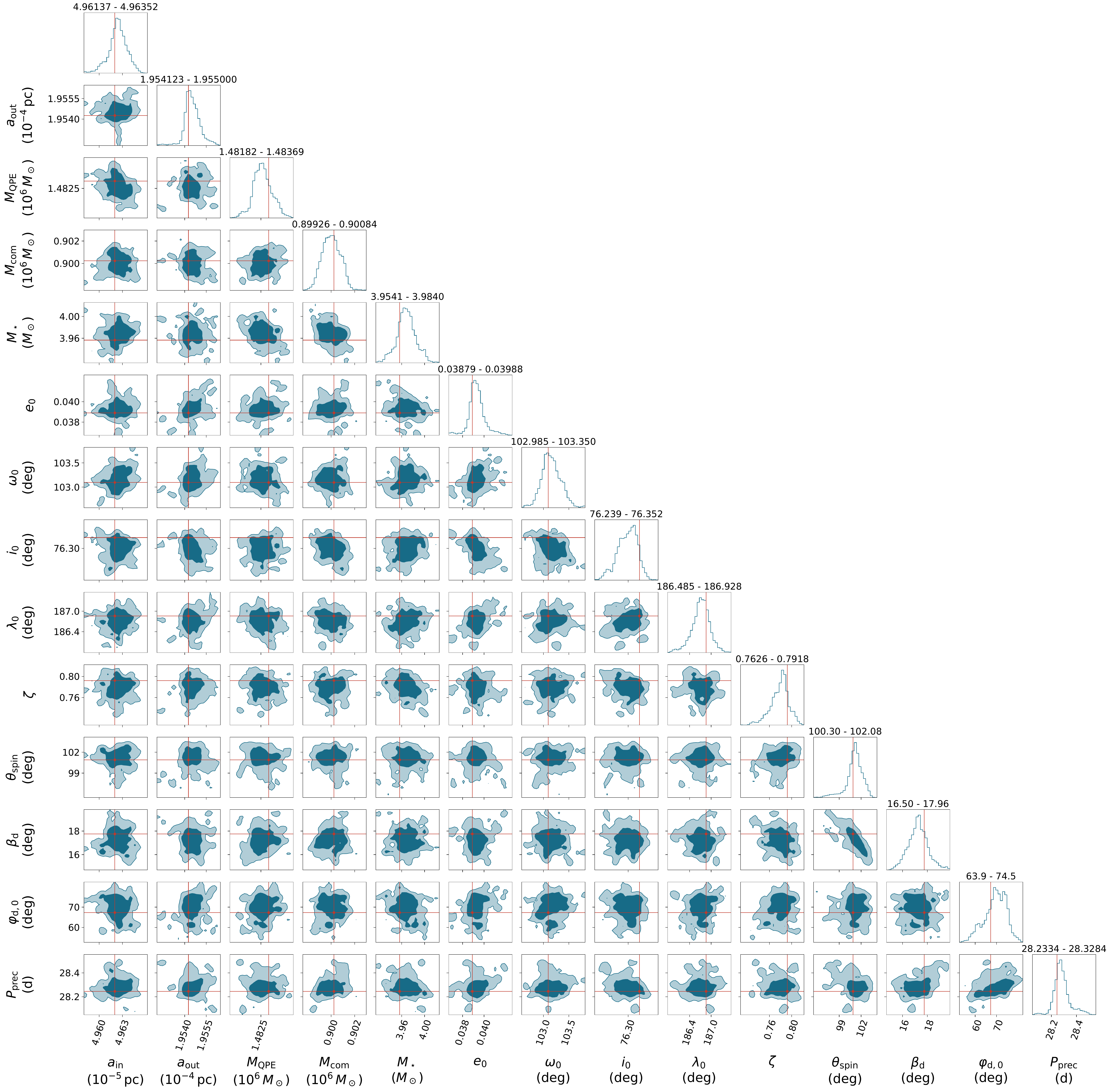}
    \caption{
    \textbf{Posteriors of the Ansky QPE parameters.} The red lines show the best-fit parameters. Only the physical parameters are shown, so the corner plot does not include parameters describing the timing offset and scatter.}
    \label{fig:MCMC_corner_plot}
\end{figure}

We fit 34 QPE peak times from 2024 to early 2026 using the \texttt{emcee}
ensemble sampler \cite{Foreman-Mackey_2013}, with 48 walkers and 1000 completed
steps per walker. The best-fit parameters are given in
Table~\ref{tab:SMBBH_parameters}, the predicted peaks are shown in
Fig.~\ref{fig:QPE_fit}, and the corresponding corner plot is presented in
Fig.~\ref{fig:MCMC_corner_plot}. The joint 2024--2026 fit yields a reduced
chi-square of $\chi_\nu^2\simeq2.25$ and an intrinsic timing scatter of
$\sigma_{\rm int}\simeq0.58\,\mathrm{d}$, the latter of which
may reflect the presence of a geometrically thick disc which can blur the
collision time and hence the QPE peak \cite{Zhu_2026}.

\begin{figure}[p]
    \centering
    \includegraphics[width=0.96\textwidth]{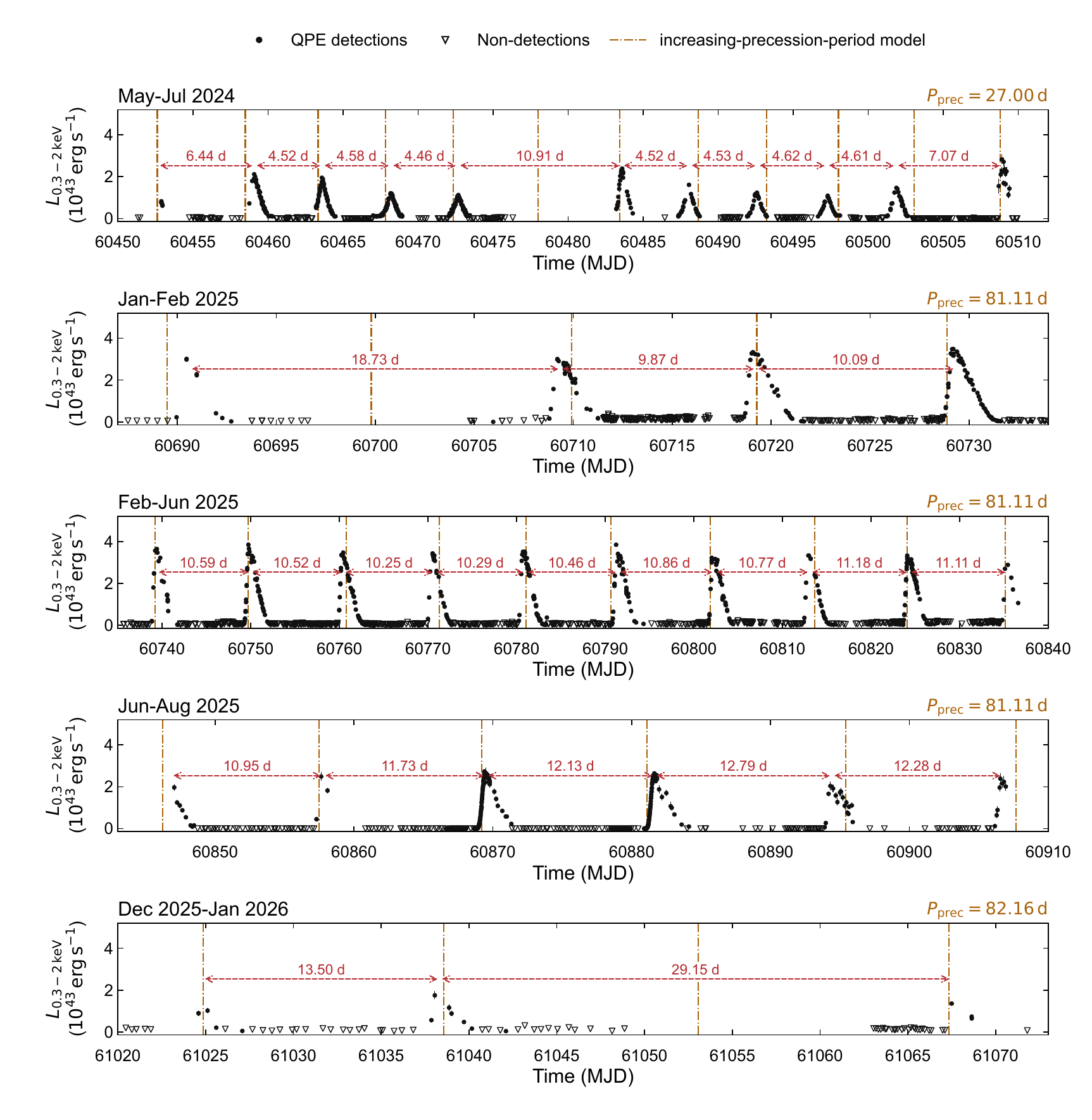}
    \caption{\textbf{The same as Fig.~\ref{fig:QPE_fit}, but for the increasing-precession-period model.}
    Orange dash-dotted lines mark the predicted QPE times. The fitted precession
    period is given in each panel.}
    \label{fig:precession_comparison}
\end{figure}

We find that the time offset $\Delta t\simeq+11.57\,\mathrm{d}$ can be removed if we introduce a variation in the disc precession period. In our fiducial model the disc precession period remains constant across all QPE epochs. However, Eq.~\ref{eq:disc_alignment_timescale} suggests
that the precession period may increase. Indeed, when we allow the precession
period to vary across the three epochs, the
intrinsic timing scatter decreases to $\sim0.5\,\mathrm{d}$ even when we set $\Delta t=0$, with inferred
periods of 27, 81 and 82 days for 2024, 2025 and 2026, respectively, with the largest improvement in the 2026 epoch.
Figure~\ref{fig:precession_comparison} shows the predicted QPE times for
this model on the same X-ray light curves. This test suggests that allowing the disc precession rate to evolve can further improve
the timing fit. 

Alternatively, star--disc collisions might also influence the long-term QPE timing. If the stellar orbit loses energy via disc collisions that give rise to QPEs, the orbital period should decay
following Ref.~\cite{Linial&Quataert_2024}
\begin{equation}
    \dot{P}_{\rm drag}\simeq-1.0\times10^{-2}
    \left(\frac{\eta_{\rm QPE}}{0.1}\right)^{-1}
    \left(\frac{E_{\rm QPE}}{4.0\times10^{48}\,\mathrm{erg}}\right)
    \left(\frac{|E_{\rm orb}|}{5.4\times10^{51}\,\mathrm{erg}}\right)^{-1},
\end{equation}
where $\eta_{\rm QPE}$ is the fraction of the dissipated collision energy radiated in the QPE, and $5.4\times10^{51}\,\mathrm{erg}$ is the typical orbital energy for our
best-fit parameters. The magnitude of this decay rate is comparable to the observed increase in the recurrence time in 2025 of $\simeq1.7\times10^{-2}$ \cite{Chakraborty_2026}. Thus, star--disc collisions could appreciably affect the inferred orbital evolution, and could be important for improving the fit.

\FloatBarrier
\backmatter

\bmhead{Acknowledgements}

This work is supported by the National Key Research and Development Program of
China (Grant No.~2021YFC2203002) and by the National
Science Foundation of China (Grant No.~12473037, 11721303, and 12473017).
F.K.L. also acknowledges support by the China Manned Space Project with Grant
No. CMS-CSST-2021-A06.

\bmhead{Code availability}

The Python code used to fit the observed QPE peak times of Ansky with
the star--disc crossing model described in Methods is available at
\url{https://github.com/leehuo1211/qpe-mbhb-timing-pipeline}.

\setlength{\bibsep}{0.85em}
\bibliography{sn-bibliography}

\begin{thebibliography}{10}
\expandafter\ifx\csname url\endcsname\relax
  \def\url#1{\burl{#1}}\fi
\expandafter\ifx\csname urlprefix\endcsname\relax\def\urlprefix{URL }\fi
\providecommand{\bibinfo}[2]{#2}
\providecommand{\eprint}[2][]{\url{#2}}
\providecommand{\doi}[1]{\url{https://doi.org/#1}}
\bibcommenthead

\bibitem{Rees_1980}
\bibinfo{author}{{Begelman}, M.~C.}, \bibinfo{author}{{Blandford}, R.~D.} \&
  \bibinfo{author}{{Rees}, M.~J.}
\newblock \bibinfo{title}{{Massive black hole binaries in active galactic
  nuclei}}.
\newblock \emph{\bibinfo{journal}{Nature}} \textbf{\bibinfo{volume}{287}},
  \bibinfo{pages}{307--309} (\bibinfo{year}{1980}).

\bibitem{Volonteri_2002}
\bibinfo{author}{{Volonteri}, M.}, \bibinfo{author}{{Haardt}, F.} \&
  \bibinfo{author}{{Madau}, P.}
\newblock \bibinfo{title}{{Modelling the merging history of Binary SMBHs in
  Hierarchical Models of Galaxy Formation}}.
\newblock \emph{\bibinfo{journal}{Astrophys. Space Sci.}}
  \textbf{\bibinfo{volume}{281}}, \bibinfo{pages}{501--504}
  (\bibinfo{year}{2002}).

\bibitem{Agazie_2023}
\bibinfo{author}{{Agazie}, G.} \emph{et~al.}
\newblock \bibinfo{title}{{The NANOGrav 15 yr Data Set: Bayesian Limits on
  Gravitational Waves from Individual Supermassive Black Hole Binaries}}.
\newblock \emph{\bibinfo{journal}{Astrophys. J. Lett.}}
  \textbf{\bibinfo{volume}{951}}, \bibinfo{pages}{L50} (\bibinfo{year}{2023}).

\bibitem{Xu_2023}
\bibinfo{author}{{Xu}, H.} \emph{et~al.}
\newblock \bibinfo{title}{{Searching for the Nano-Hertz Stochastic
  Gravitational Wave Background with the Chinese Pulsar Timing Array Data
  Release I}}.
\newblock \emph{\bibinfo{journal}{Res. Astron. Astrophys.}}
  \textbf{\bibinfo{volume}{23}}, \bibinfo{pages}{075024}
  (\bibinfo{year}{2023}).

\bibitem{Reardon_2023}
\bibinfo{author}{{Reardon}, D.~J.} \emph{et~al.}
\newblock \bibinfo{title}{{Search for an Isotropic Gravitational-wave
  Background with the Parkes Pulsar Timing Array}}.
\newblock \emph{\bibinfo{journal}{Astrophys. J. Lett.}}
  \textbf{\bibinfo{volume}{951}}, \bibinfo{pages}{L6} (\bibinfo{year}{2023}).

\bibitem{EPTA-Collaboration_2023}
\bibinfo{author}{{EPTA Collaboration}} \emph{et~al.}
\newblock \bibinfo{title}{{The second data release from the European Pulsar
  Timing Array. III. Search for gravitational wave signals}}.
\newblock \emph{\bibinfo{journal}{Astron. Astrophys.}}
  \textbf{\bibinfo{volume}{678}}, \bibinfo{pages}{A50} (\bibinfo{year}{2023}).

\bibitem{Colpi_2024}
\bibinfo{author}{{Colpi}, M.} \emph{et~al.}
\newblock \bibinfo{title}{{LISA Definition Study Report}}.
\newblock \bibinfo{howpublished}{Preprint at
  \url{https://arxiv.org/abs/2402.07571}} (\bibinfo{year}{2024}).

\bibitem{Ivanov_2005}
\bibinfo{author}{{Ivanov}, P.~B.}, \bibinfo{author}{{Polnarev}, A.~G.} \&
  \bibinfo{author}{{Saha}, P.}
\newblock \bibinfo{title}{{The tidal disruption rate in dense galactic cusps
  containing a supermassive binary black hole}}.
\newblock \emph{\bibinfo{journal}{Mon. Not. R. Astron. Soc.}}
  \textbf{\bibinfo{volume}{358}}, \bibinfo{pages}{1361--1378}
  (\bibinfo{year}{2005}).

\bibitem{Chen_2009}
\bibinfo{author}{{Chen}, X.}, \bibinfo{author}{{Madau}, P.},
  \bibinfo{author}{{Sesana}, A.} \& \bibinfo{author}{{Liu}, F.~K.}
\newblock \bibinfo{title}{{Enhanced Tidal Disruption Rates from Massive Black
  Hole Binaries}}.
\newblock \emph{\bibinfo{journal}{Astrophys. J. Lett.}}
  \textbf{\bibinfo{volume}{697}}, \bibinfo{pages}{L149--L152}
  (\bibinfo{year}{2009}).

\bibitem{Liu_2009}
\bibinfo{author}{{Liu}, F.~K.}, \bibinfo{author}{{Li}, S.} \&
  \bibinfo{author}{{Chen}, X.}
\newblock \bibinfo{title}{{Interruption of Tidal-Disruption Flares by
  Supermassive Black Hole Binaries}}.
\newblock \emph{\bibinfo{journal}{Astrophys. J. Lett.}}
  \textbf{\bibinfo{volume}{706}}, \bibinfo{pages}{L133--L137}
  (\bibinfo{year}{2009}).

\bibitem{Liu_2014}
\bibinfo{author}{{Liu}, F.~K.}, \bibinfo{author}{{Li}, S.} \&
  \bibinfo{author}{{Komossa}, S.}
\newblock \bibinfo{title}{{A Milliparsec Supermassive Black Hole Binary
  Candidate in the Galaxy SDSS J120136.02+300305.5}}.
\newblock \emph{\bibinfo{journal}{Astrophys. J.}}
  \textbf{\bibinfo{volume}{786}}, \bibinfo{pages}{103} (\bibinfo{year}{2014}).

\bibitem{Shu_2020}
\bibinfo{author}{{Shu}, X.} \emph{et~al.}
\newblock \bibinfo{title}{{X-ray flares from the stellar tidal disruption by a
  candidate supermassive black hole binary}}.
\newblock \emph{\bibinfo{journal}{Nat. Commun.}} \textbf{\bibinfo{volume}{11}},
  \bibinfo{pages}{5876} (\bibinfo{year}{2020}).

\bibitem{Miniutti_2019}
\bibinfo{author}{{Miniutti}, G.} \emph{et~al.}
\newblock \bibinfo{title}{{Nine-hour X-ray quasi-periodic eruptions from a
  low-mass black hole galactic nucleus}}.
\newblock \emph{\bibinfo{journal}{Nature}} \textbf{\bibinfo{volume}{573}},
  \bibinfo{pages}{381--384} (\bibinfo{year}{2019}).

\bibitem{Nicholl_2024}
\bibinfo{author}{{Nicholl}, M.} \emph{et~al.}
\newblock \bibinfo{title}{{Quasi-periodic X-ray eruptions years after a nearby
  tidal disruption event}}.
\newblock \emph{\bibinfo{journal}{Nature}} \textbf{\bibinfo{volume}{634}},
  \bibinfo{pages}{804--808} (\bibinfo{year}{2024}).

\bibitem{Chakraborty_2025a}
\bibinfo{author}{{Chakraborty}, J.} \emph{et~al.}
\newblock \bibinfo{title}{{Discovery of Quasiperiodic Eruptions in the Tidal
  Disruption Event and Extreme Coronal Line Emitter AT2022upj: Implications for
  the QPE/TDE Fraction and a Connection to ECLEs}}.
\newblock \emph{\bibinfo{journal}{Astrophys. J. Lett.}}
  \textbf{\bibinfo{volume}{983}}, \bibinfo{pages}{L39} (\bibinfo{year}{2025}).

\bibitem{Xian_2021}
\bibinfo{author}{{Xian}, J.}, \bibinfo{author}{{Zhang}, F.},
  \bibinfo{author}{{Dou}, L.}, \bibinfo{author}{{He}, J.} \&
  \bibinfo{author}{{Shu}, X.}
\newblock \bibinfo{title}{{X-Ray Quasi-periodic Eruptions Driven by Star-Disk
  Collisions: Application to GSN069 and Probing the Spin of Massive Black
  Holes}}.
\newblock \emph{\bibinfo{journal}{Astrophys. J. Lett.}}
  \textbf{\bibinfo{volume}{921}}, \bibinfo{pages}{L32} (\bibinfo{year}{2021}).

\bibitem{Linial&Metzger_2023}
\bibinfo{author}{{Linial}, I.} \& \bibinfo{author}{{Metzger}, B.~D.}
\newblock \bibinfo{title}{{EMRI + TDE = QPE: Periodic X-Ray Flares from
  Star-Disk Collisions in Galactic Nuclei}}.
\newblock \emph{\bibinfo{journal}{Astrophys. J.}}
  \textbf{\bibinfo{volume}{957}}, \bibinfo{pages}{34} (\bibinfo{year}{2023}).

\bibitem{Hills_1988}
\bibinfo{author}{Hills, J.~G.}
\newblock \bibinfo{title}{Hyper-velocity and tidal stars from binaries
  disrupted by a massive galactic black hole}.
\newblock \emph{\bibinfo{journal}{Nature}} \textbf{\bibinfo{volume}{331}},
  \bibinfo{pages}{687--689} (\bibinfo{year}{1988}).

\bibitem{Cao_2025}
\bibinfo{author}{{Cao}, C.}, \bibinfo{author}{{Liu}, F.~K.},
  \bibinfo{author}{{Chen}, X.} \& \bibinfo{author}{{Li}, S.}
\newblock \bibinfo{title}{{Formation Rate of Quasiperiodic Eruptions in
  Galactic Nuclei Containing Single and Dual Supermassive Black Holes}}.
\newblock \emph{\bibinfo{journal}{Astrophys. J. Lett.}}
  \textbf{\bibinfo{volume}{978}}, \bibinfo{pages}{L7} (\bibinfo{year}{2025}).

\bibitem{Wevers_2022}
\bibinfo{author}{{Wevers}, T.}, \bibinfo{author}{{Pasham}, D.~R.},
  \bibinfo{author}{{Jalan}, P.}, \bibinfo{author}{{Rakshit}, S.} \&
  \bibinfo{author}{{Arcodia}, R.}
\newblock \bibinfo{title}{{Host galaxy properties of quasi-periodically
  erupting X-ray sources}}.
\newblock \emph{\bibinfo{journal}{Astron. Astrophys.}}
  \textbf{\bibinfo{volume}{659}}, \bibinfo{pages}{L2} (\bibinfo{year}{2022}).

\bibitem{Miniutti_2024}
\bibinfo{author}{{Miniutti}, G.} \emph{et~al.}
\newblock \bibinfo{title}{{Eppur si muove: Evidence of disc precession or a
  sub-milliparsec SMBH binary in the QPE-emitting galaxy GSN 069}}.
\newblock \emph{\bibinfo{journal}{Astron. Astrophys.}}
  \textbf{\bibinfo{volume}{693}}, \bibinfo{pages}{A179} (\bibinfo{year}{2025}).

\bibitem{Franchini_2023}
\bibinfo{author}{{Franchini}, A.} \emph{et~al.}
\newblock \bibinfo{title}{{Quasi-periodic eruptions from impacts between the
  secondary and a rigidly precessing accretion disc in an extreme mass-ratio
  inspiral system}}.
\newblock \emph{\bibinfo{journal}{Astron. Astrophys.}}
  \textbf{\bibinfo{volume}{675}}, \bibinfo{pages}{A100} (\bibinfo{year}{2023}).

\bibitem{Chakraborty_2025}
\bibinfo{author}{{Chakraborty}, J.} \emph{et~al.}
\newblock \bibinfo{title}{{Prospects for EMRI/MBH Parameter Estimation Using
  Quasiperiodic Eruption Timings: Short-timescale Analysis}}.
\newblock \emph{\bibinfo{journal}{Astrophys. J.}}
  \textbf{\bibinfo{volume}{992}}, \bibinfo{pages}{120} (\bibinfo{year}{2025}).

\bibitem{Zhou_2025}
\bibinfo{author}{{Zhou}, C.}, \bibinfo{author}{{Pan}, Z.},
  \bibinfo{author}{{Jiang}, N.} \& \bibinfo{author}{{Zhao}, W.}
\newblock \bibinfo{title}{{Dynamical measurement of supermassive black hole
  masses: QPE timing method}}.
\newblock \emph{\bibinfo{journal}{Mon. Not. R. Astron. Soc.}}
  \textbf{\bibinfo{volume}{543}}, \bibinfo{pages}{1816--1832}
  (\bibinfo{year}{2025}).

\bibitem{Chakraborty_2026}
\bibinfo{author}{{Chakraborty}, J.} \emph{et~al.}
\newblock \bibinfo{title}{{A Positive Period Derivative in the Quasiperiodic
  Eruptions of ZTF19acnskyy}}.
\newblock \emph{\bibinfo{journal}{Astrophys. J. Lett.}}
  \textbf{\bibinfo{volume}{1001}}, \bibinfo{pages}{L6} (\bibinfo{year}{2026}).

\bibitem{Zhou_2026}
\bibinfo{author}{{Zhou}, C.}, \bibinfo{author}{{Zhang}, Z.},
  \bibinfo{author}{{Pan}, Z.} \& \bibinfo{author}{{Zhao}, W.}
\newblock \bibinfo{title}{{A Note on QPE Timing: False Alarms in O-C}}.
\newblock \bibinfo{howpublished}{Preprint at
  \url{https://arxiv.org/abs/2605.29382}} (\bibinfo{year}{2026}).

\bibitem{Zeng_2026}
\bibinfo{author}{{Zeng}, Y.}, \bibinfo{author}{{Pan}, Z.},
  \bibinfo{author}{{Liu}, B.} \& \bibinfo{author}{{Zhou}, C.}
\newblock \bibinfo{title}{{No evidence for a supermassive black hole binary in
  GSN 069}}.
\newblock \bibinfo{howpublished}{Preprint at
  \url{https://arxiv.org/abs/2608.05534}} (\bibinfo{year}{2026}).

\bibitem{King_2025}
\bibinfo{author}{{King}, A.}
\newblock \bibinfo{title}{{The rapidly changing period of the QPE source 1ES
  1927+654}}.
\newblock \emph{\bibinfo{journal}{Mon. Not. R. Astron. Soc.}}
  \textbf{\bibinfo{volume}{541}}, \bibinfo{pages}{L35--L36}
  (\bibinfo{year}{2025}).

\bibitem{Hernandez-Garcia_2025a}
\bibinfo{author}{{Hern{\'a}ndez-Garc{\'\i}a}, L.} \emph{et~al.}
\newblock \bibinfo{title}{{Discovery of extreme quasi-periodic eruptions in a
  newly accreting massive black hole}}.
\newblock \emph{\bibinfo{journal}{Nat. Astron.}} \textbf{\bibinfo{volume}{9}},
  \bibinfo{pages}{895--906} (\bibinfo{year}{2025}).

\bibitem{Hernandez-Garcia_2025b}
\bibinfo{author}{{Hern{\'a}ndez-Garc{\'\i}a}, L.} \emph{et~al.}
\newblock \bibinfo{title}{{NICER observations reveal doubled timescales in
  Ansky's quasi-periodic eruptions}}.
\newblock \emph{\bibinfo{journal}{Astron. Astrophys.}}
  \textbf{\bibinfo{volume}{703}}, \bibinfo{pages}{A263} (\bibinfo{year}{2025}).

\bibitem{Sanchez-Saez_2024}
\bibinfo{author}{{S{\'a}nchez-S{\'a}ez}, P.} \emph{et~al.}
\newblock \bibinfo{title}{{SDSS1335+0728: The awakening of a
  {\ensuremath{\sim}}{}10$^{6}$ M$_{{\ensuremath{\odot}}}$ black hole}}.
\newblock \emph{\bibinfo{journal}{Astron. Astrophys.}}
  \textbf{\bibinfo{volume}{688}}, \bibinfo{pages}{A157} (\bibinfo{year}{2024}).

\bibitem{Zhu_2025}
\bibinfo{author}{Zhu, J.} \emph{et~al.}
\newblock \bibinfo{title}{Ultraviolet spectral evidence for ansky as a slowly
  evolving featureless tidal disruption event with quasiperiodic eruptions}.
\newblock \emph{\bibinfo{journal}{Astrophys. J. Lett.}}
  \textbf{\bibinfo{volume}{994}}, \bibinfo{pages}{L16} (\bibinfo{year}{2025}).
\newblock \urlprefix\url{http://dx.doi.org/10.3847/2041-8213/ae19ea}.

\bibitem{Linial_2025}
\bibinfo{author}{{Linial}, I.}, \bibinfo{author}{{Metzger}, B.~D.} \&
  \bibinfo{author}{{Quataert}, E.}
\newblock \bibinfo{title}{{QPEs from EMRI Debris Streams Impacting Accretion
  Disks in Galactic Nuclei}}.
\newblock \emph{\bibinfo{journal}{Astrophys. J.}}
  \textbf{\bibinfo{volume}{991}}, \bibinfo{pages}{147} (\bibinfo{year}{2025}).

\bibitem{Sanchez-Saez_2026}
\bibinfo{author}{{S{\'a}nchez-S{\'a}ez}, P.} \emph{et~al.}
\newblock \bibinfo{title}{{Spatially resolved optical and mid-infrared
  spectroscopy of SDSS1335+0728: implications for the origin of the Ansky
  event}}.
\newblock \bibinfo{howpublished}{Preprint at
  \url{https://arxiv.org/abs/2607.00921}} (\bibinfo{year}{2026}).

\bibitem{Wang_Ansky_2026}
\bibinfo{author}{Wang, N.}, \bibinfo{author}{Liu, T.}, \bibinfo{author}{Qi,
  Y.-Q.} \& \bibinfo{author}{Xing, J.-T.}
\newblock \bibinfo{title}{{Ansky}: Quasi-periodic eruptions in a supermassive
  black hole binary}.
\newblock \bibinfo{howpublished}{Preprint at
  \url{https://arxiv.org/abs/2612.07076}} (\bibinfo{year}{2026}).

\bibitem{Artymowicz&Lubow_1994}
\bibinfo{author}{{Artymowicz}, P.} \& \bibinfo{author}{{Lubow}, S.~H.}
\newblock \bibinfo{title}{{Dynamics of Binary-Disk Interaction. I. Resonances
  and Disk Gap Sizes}}.
\newblock \emph{\bibinfo{journal}{Astrophys. J.}}
  \textbf{\bibinfo{volume}{421}}, \bibinfo{pages}{651--667}
  (\bibinfo{year}{1994}).

\bibitem{Guo_2026}
\bibinfo{author}{{Guo}, H.} \emph{et~al.}
\newblock \bibinfo{title}{{Evidence for a Delayed Ultraviolet Counterpart to
  X-Ray Quasiperiodic Eruptions in Ansky}}.
\newblock \emph{\bibinfo{journal}{Astrophys. J. Lett.}}
  \textbf{\bibinfo{volume}{1000}}, \bibinfo{pages}{L57} (\bibinfo{year}{2026}).

\bibitem{Yao&Quataert_2026}
\bibinfo{author}{{Yao}, P.~Z.} \& \bibinfo{author}{{Quataert}, E.}
\newblock \bibinfo{title}{{Mass Transfer in Tidally Heated Stars Orbiting
  Massive Black Holes and Implications for Repeating Nuclear Transients}}.
\newblock \emph{\bibinfo{journal}{Open J. Astrophys.}}
  \textbf{\bibinfo{volume}{9}} (\bibinfo{year}{2026}).
\newblock \urlprefix\url{https://doi.org/10.33232/001c.164077}.

\bibitem{Peters_1964}
\bibinfo{author}{{Peters}, P.~C.}
\newblock \emph{\bibinfo{title}{{Gravitational Radiation and the Motion of Two
  Point Masses}}}.
\newblock Ph.D. thesis, \bibinfo{school}{California Institute of Technology}
  (\bibinfo{year}{1964}).

\bibitem{Robson_2019}
\bibinfo{author}{{Robson}, T.}, \bibinfo{author}{{Cornish}, N.~J.} \&
  \bibinfo{author}{{Liu}, C.}
\newblock \bibinfo{title}{{The construction and use of LISA sensitivity
  curves}}.
\newblock \emph{\bibinfo{journal}{Class. Quantum Grav.}}
  \textbf{\bibinfo{volume}{36}}, \bibinfo{pages}{105011}
  (\bibinfo{year}{2019}).

\bibitem{Chen_2022}
\bibinfo{author}{{Chen}, X.}, \bibinfo{author}{{Qiu}, Y.},
  \bibinfo{author}{{Li}, S.} \& \bibinfo{author}{{Liu}, F.~K.}
\newblock \bibinfo{title}{{Milli-Hertz Gravitational-wave Background Produced
  by Quasiperiodic Eruptions}}.
\newblock \emph{\bibinfo{journal}{Astrophys. J.}}
  \textbf{\bibinfo{volume}{930}}, \bibinfo{pages}{122} (\bibinfo{year}{2022}).

\bibitem{Black_2026}
\bibinfo{author}{{Black}, B.}, \bibinfo{author}{{Chen}, X.} \&
  \bibinfo{author}{{Pan}, Z.}
\newblock \bibinfo{title}{{Extreme Mass Ratio Inspirals in Light of
  Quasi-periodic Eruptions: Milli-Hertz Gravitational Wave Background}}.
\newblock \bibinfo{howpublished}{Preprint at
  \url{https://arxiv.org/abs/2606.27661}} (\bibinfo{year}{2026}).

\bibitem{Yao_2025}
\bibinfo{author}{{Yao}, P.~Z.}, \bibinfo{author}{{Quataert}, E.},
  \bibinfo{author}{{Jiang}, Y.-F.}, \bibinfo{author}{{Lu}, W.} \&
  \bibinfo{author}{{White}, C.~J.}
\newblock \bibinfo{title}{{Star-Disk Collisions: Implications for
  Quasi-periodic Eruptions and Other Transients near Supermassive Black
  Holes}}.
\newblock \emph{\bibinfo{journal}{Astrophys. J.}}
  \textbf{\bibinfo{volume}{978}}, \bibinfo{pages}{91} (\bibinfo{year}{2025}).

\bibitem{Liu_2025}
\bibinfo{author}{{Liu}, C.}, \bibinfo{author}{{Yarza}, R.} \&
  \bibinfo{author}{{Ramirez-Ruiz}, E.}
\newblock \bibinfo{title}{{Repeating Partial Tidal Encounters of Sun-like Stars
  Leading to Their Complete Disruption}}.
\newblock \emph{\bibinfo{journal}{Astrophys. J.}}
  \textbf{\bibinfo{volume}{979}}, \bibinfo{pages}{40} (\bibinfo{year}{2025}).

\bibitem{Chakraborty_2024}
\bibinfo{author}{{Chakraborty}, J.} \emph{et~al.}
\newblock \bibinfo{title}{{Testing EMRI Models for Quasi-periodic Eruptions
  with 3.5 yr of Monitoring eRO-QPE1}}.
\newblock \emph{\bibinfo{journal}{Astrophys. J.}}
  \textbf{\bibinfo{volume}{965}}, \bibinfo{pages}{12} (\bibinfo{year}{2024}).

\bibitem{Park_2024}
\bibinfo{author}{{Park}, S.} \& \bibinfo{author}{{Nasipak}, Z.}
\newblock \bibinfo{title}{{KerrGeoPy: A Python Package for Computing Timelike
  Geodesics in Kerr Spacetime}}.
\newblock \emph{\bibinfo{journal}{J. Open Source Softw.}}
  \textbf{\bibinfo{volume}{9}}, \bibinfo{pages}{6587} (\bibinfo{year}{2024}).

\bibitem{Yao_2026}
\bibinfo{author}{{Yao}, P.~Z.}, \bibinfo{author}{{Quataert}, E.},
  \bibinfo{author}{{Jiang}, Y.-F.} \& \bibinfo{author}{{Linial}, I.}
\newblock \bibinfo{title}{{Star-Disk Collisions II: Debris Stream Dynamics and
  Implications for QPEs and Other Transients Near SMBHs}}.
\newblock \bibinfo{howpublished}{Preprint at
  \url{https://arxiv.org/abs/2607.08823}} (\bibinfo{year}{2026}).

\bibitem{Sobol_1967}
\bibinfo{author}{Sobol', I.~M.}
\newblock \bibinfo{title}{On the distribution of points in a cube and the
  approximate evaluation of integrals}.
\newblock \emph{\bibinfo{journal}{USSR Comput. Math. Math. Phys.}}
  \textbf{\bibinfo{volume}{7}}, \bibinfo{pages}{86--112}
  (\bibinfo{year}{1967}).

\bibitem{Rein_2012}
\bibinfo{author}{{Rein}, H.} \& \bibinfo{author}{{Liu}, S.-F.}
\newblock \bibinfo{title}{{REBOUND: an open-source multi-purpose N-body code
  for collisional dynamics}}.
\newblock \emph{\bibinfo{journal}{Astron. Astrophys.}}
  \textbf{\bibinfo{volume}{537}}, \bibinfo{pages}{A128} (\bibinfo{year}{2012}).

\bibitem{Rein_2015}
\bibinfo{author}{{Rein}, H.} \& \bibinfo{author}{{Spiegel}, D.~S.}
\newblock \bibinfo{title}{{IAS15: a fast, adaptive, high-order integrator for
  gravitational dynamics, accurate to machine precision over a billion
  orbits}}.
\newblock \emph{\bibinfo{journal}{Mon. Not. R. Astron. Soc.}}
  \textbf{\bibinfo{volume}{446}}, \bibinfo{pages}{1424--1437}
  (\bibinfo{year}{2015}).

\bibitem{Rein_2020}
\bibinfo{author}{{Tamayo}, D.}, \bibinfo{author}{{Rein}, H.},
  \bibinfo{author}{{Shi}, P.} \& \bibinfo{author}{{Hernandez}, D.~M.}
\newblock \bibinfo{title}{{REBOUNDx: a library for adding conservative and
  dissipative forces to otherwise symplectic N-body integrations}}.
\newblock \emph{\bibinfo{journal}{Mon. Not. R. Astron. Soc.}}
  \textbf{\bibinfo{volume}{491}}, \bibinfo{pages}{2885--2901}
  (\bibinfo{year}{2020}).

\bibitem{Blaes_2002}
\bibinfo{author}{{Blaes}, O.}, \bibinfo{author}{{Lee}, M.~H.} \&
  \bibinfo{author}{{Socrates}, A.}
\newblock \bibinfo{title}{{The Kozai Mechanism and the Evolution of Binary
  Supermassive Black Holes}}.
\newblock \emph{\bibinfo{journal}{Astrophys. J.}}
  \textbf{\bibinfo{volume}{578}}, \bibinfo{pages}{775--786}
  (\bibinfo{year}{2002}).

\bibitem{Naoz_2016}
\bibinfo{author}{{Naoz}, S.}
\newblock \bibinfo{title}{{The Eccentric Kozai-Lidov Effect and Its
  Applications}}.
\newblock \emph{\bibinfo{journal}{Annu. Rev. Astron. Astrophys.}}
  \textbf{\bibinfo{volume}{54}}, \bibinfo{pages}{441--489}
  (\bibinfo{year}{2016}).

\bibitem{Guillochon_2013}
\bibinfo{author}{{Guillochon}, J.} \& \bibinfo{author}{{Ramirez-Ruiz}, E.}
\newblock \bibinfo{title}{{Hydrodynamical Simulations to Determine the Feeding
  Rate of Black Holes by the Tidal Disruption of Stars: The Importance of the
  Impact Parameter and Stellar Structure}}.
\newblock \emph{\bibinfo{journal}{Astrophys. J.}}
  \textbf{\bibinfo{volume}{767}}, \bibinfo{pages}{25} (\bibinfo{year}{2013}).

\bibitem{Tout_1996}
\bibinfo{author}{Tout, C.~A.}, \bibinfo{author}{Pols, O.~R.},
  \bibinfo{author}{Eggleton, P.~P.} \& \bibinfo{author}{Han, Z.}
\newblock \bibinfo{title}{Zero-age main-sequence radii and luminosities as
  analytic functions of mass and metallicity}.
\newblock \emph{\bibinfo{journal}{Mon. Not. R. Astron. Soc.}}
  \textbf{\bibinfo{volume}{281}}, \bibinfo{pages}{257--262}
  (\bibinfo{year}{1996}).
\newblock \urlprefix\url{https://doi.org/10.1093/mnras/281.1.257}.

\bibitem{Hurley_2000}
\bibinfo{author}{{Hurley}, J.~R.}, \bibinfo{author}{{Pols}, O.~R.} \&
  \bibinfo{author}{{Tout}, C.~A.}
\newblock \bibinfo{title}{{Comprehensive analytic formulae for stellar
  evolution as a function of mass and metallicity}}.
\newblock \emph{\bibinfo{journal}{Mon. Not. R. Astron. Soc.}}
  \textbf{\bibinfo{volume}{315}}, \bibinfo{pages}{543--569}
  (\bibinfo{year}{2000}).

\bibitem{Sepinsky_2007}
\bibinfo{author}{{Sepinsky}, J.~F.}, \bibinfo{author}{{Willems}, B.},
  \bibinfo{author}{{Kalogera}, V.} \& \bibinfo{author}{{Rasio}, F.~A.}
\newblock \bibinfo{title}{{Interacting Binaries with Eccentric Orbits: Secular
  Orbital Evolution Due to Conservative Mass Transfer}}.
\newblock \emph{\bibinfo{journal}{Astrophys. J.}}
  \textbf{\bibinfo{volume}{667}}, \bibinfo{pages}{1170--1184}
  (\bibinfo{year}{2007}).

\bibitem{Sepinsky_2009}
\bibinfo{author}{{Sepinsky}, J.~F.}, \bibinfo{author}{{Willems}, B.},
  \bibinfo{author}{{Kalogera}, V.} \& \bibinfo{author}{{Rasio}, F.~A.}
\newblock \bibinfo{title}{{Interacting Binaries with Eccentric Orbits. II.
  Secular Orbital Evolution due to Non-conservative Mass Transfer}}.
\newblock \emph{\bibinfo{journal}{Astrophys. J.}}
  \textbf{\bibinfo{volume}{702}}, \bibinfo{pages}{1387--1392}
  (\bibinfo{year}{2009}).

\bibitem{Linial&Sari_2017}
\bibinfo{author}{{Linial}, I.} \& \bibinfo{author}{{Sari}, R.}
\newblock \bibinfo{title}{{Mass-loss through the L2 Lagrange point -
  application to main-sequence EMRI}}.
\newblock \emph{\bibinfo{journal}{Mon. Not. R. Astron. Soc.}}
  \textbf{\bibinfo{volume}{469}}, \bibinfo{pages}{2441--2454}
  (\bibinfo{year}{2017}).

\bibitem{Linial&Sari_2023}
\bibinfo{author}{{Linial}, I.} \& \bibinfo{author}{{Sari}, R.}
\newblock \bibinfo{title}{{Unstable Mass Transfer from a Main-sequence Star to
  a Supermassive Black Hole and Quasiperiodic Eruptions}}.
\newblock \emph{\bibinfo{journal}{Astrophys. J.}}
  \textbf{\bibinfo{volume}{945}}, \bibinfo{pages}{86} (\bibinfo{year}{2023}).

\bibitem{Shakura&Sunyaev_1973}
\bibinfo{author}{{Shakura}, N.~I.} \& \bibinfo{author}{{Sunyaev}, R.~A.}
\newblock \bibinfo{title}{{Black holes in binary systems. Observational
  appearance.}}
\newblock \emph{\bibinfo{journal}{Astron. Astrophys.}}
  \textbf{\bibinfo{volume}{24}}, \bibinfo{pages}{337--355}
  (\bibinfo{year}{1973}).

\bibitem{Burns_1976}
\bibinfo{author}{{Burns}, J.~A.}
\newblock \bibinfo{title}{{Elementary derivation of the perturbation equations
  of celestial mechanics}}.
\newblock \emph{\bibinfo{journal}{Am. J. Phys.}} \textbf{\bibinfo{volume}{44}},
  \bibinfo{pages}{944--949} (\bibinfo{year}{1976}).

\bibitem{Zhang_2026}
\bibinfo{author}{{Zhang}, Z.}, \bibinfo{author}{{Zhou}, C.} \&
  \bibinfo{author}{{Pan}, Z.}
\newblock \bibinfo{title}{{Secular Evolution of Quasiperiodic Eruptions:
  eRO-QPE2}}.
\newblock \bibinfo{howpublished}{Preprint at
  \url{https://arxiv.org/abs/2610.21844}} (\bibinfo{year}{2026}).

\bibitem{Stone_2012}
\bibinfo{author}{{Stone}, N.} \& \bibinfo{author}{{Loeb}, A.}
\newblock \bibinfo{title}{{Observing Lense-Thirring Precession in Tidal
  Disruption Flares}}.
\newblock \emph{\bibinfo{journal}{Phys. Rev. Lett.}}
  \textbf{\bibinfo{volume}{108}}, \bibinfo{pages}{061302}
  (\bibinfo{year}{2012}).

\bibitem{Franchini_2016}
\bibinfo{author}{{Franchini}, A.}, \bibinfo{author}{{Lodato}, G.} \&
  \bibinfo{author}{{Facchini}, S.}
\newblock \bibinfo{title}{{Lense-Thirring precession around supermassive black
  holes during tidal disruption events}}.
\newblock \emph{\bibinfo{journal}{Mon. Not. R. Astron. Soc.}}
  \textbf{\bibinfo{volume}{455}}, \bibinfo{pages}{1946--1956}
  (\bibinfo{year}{2016}).

\bibitem{Zanazzi_2019}
\bibinfo{author}{{Zanazzi}, J.~J.} \& \bibinfo{author}{{Lai}, D.}
\newblock \bibinfo{title}{{Tidal disruption event discs around supermassive
  black holes: disc warp and inclination evolution}}.
\newblock \emph{\bibinfo{journal}{Mon. Not. R. Astron. Soc.}}
  \textbf{\bibinfo{volume}{487}}, \bibinfo{pages}{4965--4984}
  (\bibinfo{year}{2019}).

\bibitem{Bate_2000}
\bibinfo{author}{{Bate}, M.~R.} \emph{et~al.}
\newblock \bibinfo{title}{{Observational implications of precessing
  protostellar discs and jets}}.
\newblock \emph{\bibinfo{journal}{Mon. Not. R. Astron. Soc.}}
  \textbf{\bibinfo{volume}{317}}, \bibinfo{pages}{773--781}
  (\bibinfo{year}{2000}).

\bibitem{Zhou_2025b}
\bibinfo{author}{{Zhou}, C.}, \bibinfo{author}{{Zeng}, Y.} \&
  \bibinfo{author}{{Pan}, Z.}
\newblock \bibinfo{title}{{Secular Evolution of Quasiperiodic Eruptions}}.
\newblock \emph{\bibinfo{journal}{Astrophys. J.}}
  \textbf{\bibinfo{volume}{985}}, \bibinfo{pages}{242} (\bibinfo{year}{2025}).

\bibitem{Foreman-Mackey_2013}
\bibinfo{author}{{Foreman-Mackey}, D.}, \bibinfo{author}{{Hogg}, D.~W.},
  \bibinfo{author}{{Lang}, D.} \& \bibinfo{author}{{Goodman}, J.}
\newblock \bibinfo{title}{{emcee: The MCMC Hammer}}.
\newblock \emph{\bibinfo{journal}{Publ. Astron. Soc. Pac.}}
  \textbf{\bibinfo{volume}{125}}, \bibinfo{pages}{306--312}
  (\bibinfo{year}{2013}).

\bibitem{Zhu_2026}
\bibinfo{author}{{Zhu}, Z.}, \bibinfo{author}{{Huang}, X.},
  \bibinfo{author}{{Jiang}, Y.-F.} \& \bibinfo{author}{{Huang}, S.}
\newblock \bibinfo{title}{{Unlocking the QPE Mystery: Star-Disk Collisions in
  Realistic AGN Disks}}.
\newblock \bibinfo{howpublished}{Preprint at
  \url{https://arxiv.org/abs/2609.03011}} (\bibinfo{year}{2026}).

\bibitem{Linial&Quataert_2024}
\bibinfo{author}{{Linial}, I.} \& \bibinfo{author}{{Quataert}, E.}
\newblock \bibinfo{title}{{Period evolution of repeating transients in galactic
  nuclei}}.
\newblock \emph{\bibinfo{journal}{Mon. Not. R. Astron. Soc.}}
  \textbf{\bibinfo{volume}{527}}, \bibinfo{pages}{4317--4329}
  (\bibinfo{year}{2024}).

\end{thebibliography}

\end{document}